%% file: QPKE_from_OWGAs_v3.tex
\pdfoutput=1
\documentclass[letterpaper,11pt]{article}
\usepackage{fullpage}
\usepackage{amsmath,amsfonts,amssymb,mathtools,amsthm}
\usepackage{lmodern}
\usepackage[T1]{fontenc}
\usepackage[utf8]{inputenc}
\usepackage{xcolor,aliascnt}
\usepackage{tikz}
\usetikzlibrary{arrows.meta,positioning,calc,backgrounds}
\usepackage{float}
\usepackage{graphicx}
\usepackage[final]{microtype}
\usepackage{newtxtext}
\usepackage[colorlinks=true,citecolor=blue,linkcolor=red,urlcolor=blue,backref=page,
  pdftitle={Quantum Public-Key Encryption and Oblivious State Preparation from One-Way Group Actions},
  pdfsubject={One-wayness and conversion hardness for group actions},
  pdfkeywords={quantum public-key encryption, group actions, conversion hardness}]{hyperref}
\usepackage[capitalise,noabbrev]{cleveref}
\usepackage{bookmark}

\newtheorem{theorem}{Theorem}[section]
\newaliascnt{lemma}{theorem}
\newtheorem{lemma}[lemma]{Lemma}
\aliascntresetthe{lemma}
\newaliascnt{corollary}{theorem}
\newtheorem{corollary}[corollary]{Corollary}
\aliascntresetthe{corollary}
\newaliascnt{definition}{theorem}
\newtheorem{definition}[definition]{Definition}
\aliascntresetthe{definition}
\newaliascnt{proposition}{theorem}

\aliascntresetthe{proposition}
\newaliascnt{claim}{theorem}
\newtheorem{claim}[claim]{Claim}
\aliascntresetthe{claim}
\theoremstyle{remark}
\newaliascnt{remark}{theorem}

\aliascntresetthe{remark}
\crefname{lemma}{Lemma}{Lemmas}
\crefname{theorem}{Theorem}{Theorems}
\crefname{definition}{Definition}{Definitions}
\crefname{remark}{Remark}{Remarks}
\crefname{corollary}{Corollary}{Corollaries}
\crefname{proposition}{Proposition}{Propositions}
\crefname{claim}{Claim}{Claims}
\title{Quantum Public-Key Encryption and Oblivious State Preparation\\from One-Way Group Actions}
\author{Tomoyuki Morimae\\[0.3em]
\normalsize Kyoto University, Japan}
\date{}
\begin{document}
\maketitle
\vspace{-1.5em}
\begin{abstract}
We construct IND-CPA-secure quantum public-key encryption (QPKE) with classical public keys and quantum ciphertexts from one-way group actions (OWGAs). Hhan, Morimae, and Yamakawa [EUROCRYPT 2023] constructed such QPKE from pseudorandom group actions, and it remained open whether it could be constructed from one-wayness alone. We resolve this open problem affirmatively. We also construct four-message oblivious state preparation (OSP), introduced by Bartusek and Khurana [CRYPTO 2025], from abelian OWGAs. Previously, OSP was constructed from the learning with errors assumption [Brakerski, Christiano, Mahadev, Vazirani, and Vidick, FOCS 2018] and from group actions with the extended linear hidden shift assumption [Alamati, Malavolta, and Rahimi, TCC 2022]. Our construction improves upon the latter by requiring only one-wayness, and is an alternative to the former under an assumption for which no implication to or from learning with errors is known. Our result also shows that abelian OWGAs imply proofs of quantumness, a test of a qubit, blind classical delegation of quantum computation, classical verification of quantum computation, and commitments and oblivious transfer where one party is classical, because they are constructed from OSP [Bartusek and Khurana, CRYPTO 2025].
\end{abstract}

\newpage
\tableofcontents
\newpage

\section{Introduction}

\paragraph{QPKE from pseudorandom group actions.}
Let $\mathbb{G}$ be a finite group and $\mathbb{S}$ a finite set. A group action is a map $\star:\mathbb{G}\times \mathbb{S}\to \mathbb{S}$ such that $e\star s=s$ for the identity $e$ and $(gh)\star s=g\star(h\star s)$ for all $g,h\in \mathbb{G}$ and $s\in \mathbb{S}$. Hhan, Morimae, and Yamakawa~\cite{EC:HhaMorYam23} constructed quantum public-key encryption (QPKE) with classical public keys and quantum ciphertexts from \emph{pseudorandom} group actions. A group action is pseudorandom if
\begin{align}
 \{(x,g\star x)\}_{x\leftarrow \mathbb{S},\,g\leftarrow \mathbb{G}}\ \approx_c\ \{(x,y)\}_{x,y\leftarrow \mathbb{S}}
 \label{eq:prga}
\end{align}
and
\begin{align}
 \Pr_{x,y\leftarrow \mathbb{S}}\bigl[y\in \mathbb{G}\star x\bigr]\leq\mathsf{negl}(\lambda),
 \label{eq:orbit}
\end{align}
where $\approx_c$ denotes computational indistinguishability, $\mathbb{G}\star x\coloneqq\{h\star x:h\in \mathbb{G}\}$ is the orbit of $x$, and $\lambda$ is the security parameter.\footnote{Without \cref{eq:orbit}, \cref{eq:prga} can hold statistically and thus carries no computational hardness. For example, if $\mathbb{G}$ acts on itself by left multiplication, then $(x,g\star x)$ and $(x,y)$ are identically distributed.}\textsuperscript{,}\footnote{Formally, we consider a family $\{(\mathbb{G}_\lambda,\mathbb{S}_\lambda)\}_{\lambda\in\mathbb{N}}$ instead of a single group $\mathbb{G}$ and a single set $\mathbb{S}$.}
\paragraph{One-way group actions.}
A weaker assumption is one-wayness~\cite{C:BraYun90,TCC:JQSY19}. A group action is one-way if for every quantum polynomial-time (QPT) adversary $\mathcal{A}$,
\begin{align}
 \Pr\left[k\in \mathbb{G}\ \land\ k\star x=y\ \middle|\
 \begin{array}{l}
 x\leftarrow \mathbb{S},\ g\leftarrow \mathbb{G},\ y\coloneqq g\star x\\
 k\leftarrow\mathcal{A}(1^\lambda,x,y)
 \end{array}\right]\leq\mathsf{negl}(\lambda).
 \label{eq:introow}
\end{align}
Pseudorandomness implies one-wayness.

Hhan, Morimae, and Yamakawa left open the possibility of QPKE from one-way group actions (OWGAs).
\begin{center}
\emph{Can QPKE with classical public keys be constructed from OWGAs?}
\end{center}

\paragraph{Oblivious state preparation.}
Oblivious state preparation (OSP) was introduced by Bartusek and Khurana~\cite{C:BarKhu25}. In OSP, a classical sender holding a basis bit $b$ interacts with a quantum receiver, after which the receiver holds the one-qubit state $H^b|s\rangle$ for a bit $s$ known to the sender, while the receiver learns nothing about $b$. OSP implies proofs of quantumness~\cite{FOCS:BCMVV18}, a test of a qubit~\cite{FOCS:BCMVV18,C:BGKPV23}, blind classical delegation of quantum computation~\cite{FOCS:Mahadev18a}, classical verification of quantum computation~\cite{FOCS:Mahadev18b}, and commitments and oblivious transfer (OT) where one party is classical.

OSP was constructed from the learning with errors (LWE) assumption~\cite{FOCS:BCMVV18,C:BarKhu25} and from group actions with the extended linear hidden shift (ELHS) assumption~\cite{TCC:AlaMalRah22,C:BarKhu25}.\footnote{The ELHS assumption strengthens the linear hidden shift assumption~\cite{AC:ADMP20}. The latter says that, for a free and transitive action of an abelian group $\mathbb{G}$ on $\mathbb{S}$, the tuple $(x,M,Mw\star x)$ is computationally indistinguishable from $(x,M,u)$, where $x,u\leftarrow \mathbb{S}^\ell$, $M\leftarrow \mathbb{G}^{\ell\times n}$, and $w\leftarrow\{0,1\}^n$ for any polynomial $\ell$ and a sufficiently large $n$. In the ELHS assumption, the adversary additionally receives group elements and points of $\mathbb{S}$ that are correlated with $w$.} Therefore we also have the following question.
\begin{center}
\emph{Can OSP be constructed from OWGAs?}
\end{center}

\subsection{Our results}

We answer these two questions affirmatively. We first show the following.

\begin{theorem}\label{thm:informal}
If OWGAs exist, then IND-CPA-secure QPKE with classical public keys and quantum ciphertexts exists.
\end{theorem}

\Cref{thm:informal} is proven as follows. Hhan, Morimae, and Yamakawa introduced swap-trapdoor function pairs (STFs) and a security notion for them called conversion hardness, and constructed QPKE from an STF with conversion hardness.

\begin{lemma}[\cite{EC:HhaMorYam23}]\label{lem:hmy}
If there exists an STF that satisfies conversion hardness, then there exists IND-CPA-secure QPKE with classical public keys and quantum ciphertexts.
\end{lemma}

They constructed an STF from a group action and proved its conversion hardness assuming the pseudorandomness of the group action. In this paper, we show that one-wayness suffices.

\begin{theorem}\label{lem:stf}
If OWGAs exist, then there exists an STF that satisfies conversion hardness.
\end{theorem}

\Cref{thm:informal} follows from \cref{lem:hmy,lem:stf}. We prove \cref{lem:stf} in \cref{sec:conversion}.

We next show the following.

\begin{theorem}\label{thm:informal-osp}
If abelian OWGAs exist, then four-message OSP exists.
\end{theorem}

We prove \cref{thm:informal-osp} in \cref{sec:osp}. All previously known constructions of OSP go through trapdoor claw-free functions (TCFs)~\cite{C:BarKhu25}, and TCFs are known only from LWE~\cite{FOCS:BCMVV18} and from the ELHS assumption on cryptographic group actions~\cite{TCC:AlaMalRah22}. The ELHS assumption is a non-standard assumption that implies the one-wayness of the group action, while the converse is not known. Our result shows that, for abelian group actions, one-wayness alone suffices for OSP, and therefore weakens the assumption required for OSP from group actions. Moreover, no implication is known between abelian OWGAs and LWE in either direction, and therefore our result also provides a construction of OSP from an assumption that is not known to follow from LWE.

Combining \cref{thm:informal-osp} with the results of~\cite{C:BarKhu25}, we obtain the following corollary.

\begin{corollary}\label{cor:informal-osp}
If abelian OWGAs exist, then proofs of quantumness, a test of a qubit, blind classical delegation of quantum computation, classical verification of quantum computation, and commitments and OT where one party is classical exist.
\end{corollary}

\subsection{Technical Overview}\label{sec:overview}

We first explain the idea behind \cref{lem:stf}, i.e., how conversion hardness follows from one-wayness alone.

\paragraph{The STF of Hhan, Morimae, and Yamakawa.}
Let $(\mathbb{G},\mathbb{S},\star)$ be a group action. Sample $s_0\leftarrow \mathbb{S}$ and $g\leftarrow \mathbb{G}$, and set $s_1\coloneqq g\star s_0$. The pair $(s_0,s_1)$ is public, and $g$ is the trapdoor. The STF is the pair of functions specified by $(s_0,s_1)$ as
\begin{align}
 f_0,f_1:\mathbb{G}\to \mathbb{S},\qquad f_i(h)\coloneqq h\star s_i .
\end{align}
The trapdoor $g$ converts preimages under $f_0$ into preimages under $f_1$: $f_0(h)=h\star s_0=(hg^{-1})\star(g\star s_0)=f_1(hg^{-1})$. Conversion hardness requires that this conversion be hard without the trapdoor, in the following sense. Sample $h_0\leftarrow \mathbb{G}$ and set $y\coloneqq h_0\star s_0$. Given $(s_0,s_1)$ and the state
\begin{align}
 |f_0^{-1}(y)\rangle\coloneqq\frac{1}{\sqrt{|f_0^{-1}(y)|}}\sum_{h\in f_0^{-1}(y)}|h\rangle ,
 \label{eq:overview-preimage}
\end{align}
where $f_0^{-1}(y)\coloneqq\{h\in \mathbb{G}:h\star s_0=y\}$, it must be hard to find $k\in \mathbb{G}$ with $f_1(k)=y$, i.e., with $k\star s_1=y$. In words, the adversary holds a superposition of preimages of $y$ under $f_0$ and has to produce a preimage of $y$ under $f_1$.

Hhan, Morimae, and Yamakawa proved conversion hardness from pseudorandomness of the group action~\cite{EC:HhaMorYam23}.

\paragraph{Conversion hardness from one-wayness.}
Notice that the winning condition of the adversary $\mathcal{A}$ against conversion hardness is to output $k$ such that $k\star s_1=y$, which is exactly the one-wayness problem for the input $(s_1,y)$. We therefore want a reduction $\mathcal{B}$ that receives a one-wayness challenge, which we denote by $(s_1,y)$, generates $s_0$ so that $y$ is distributed as $h_0\star s_0$ for $h_0\leftarrow \mathbb{G}$, and sends $(s_0,s_1,|f_0^{-1}(y)\rangle)$ to $\mathcal{A}$.

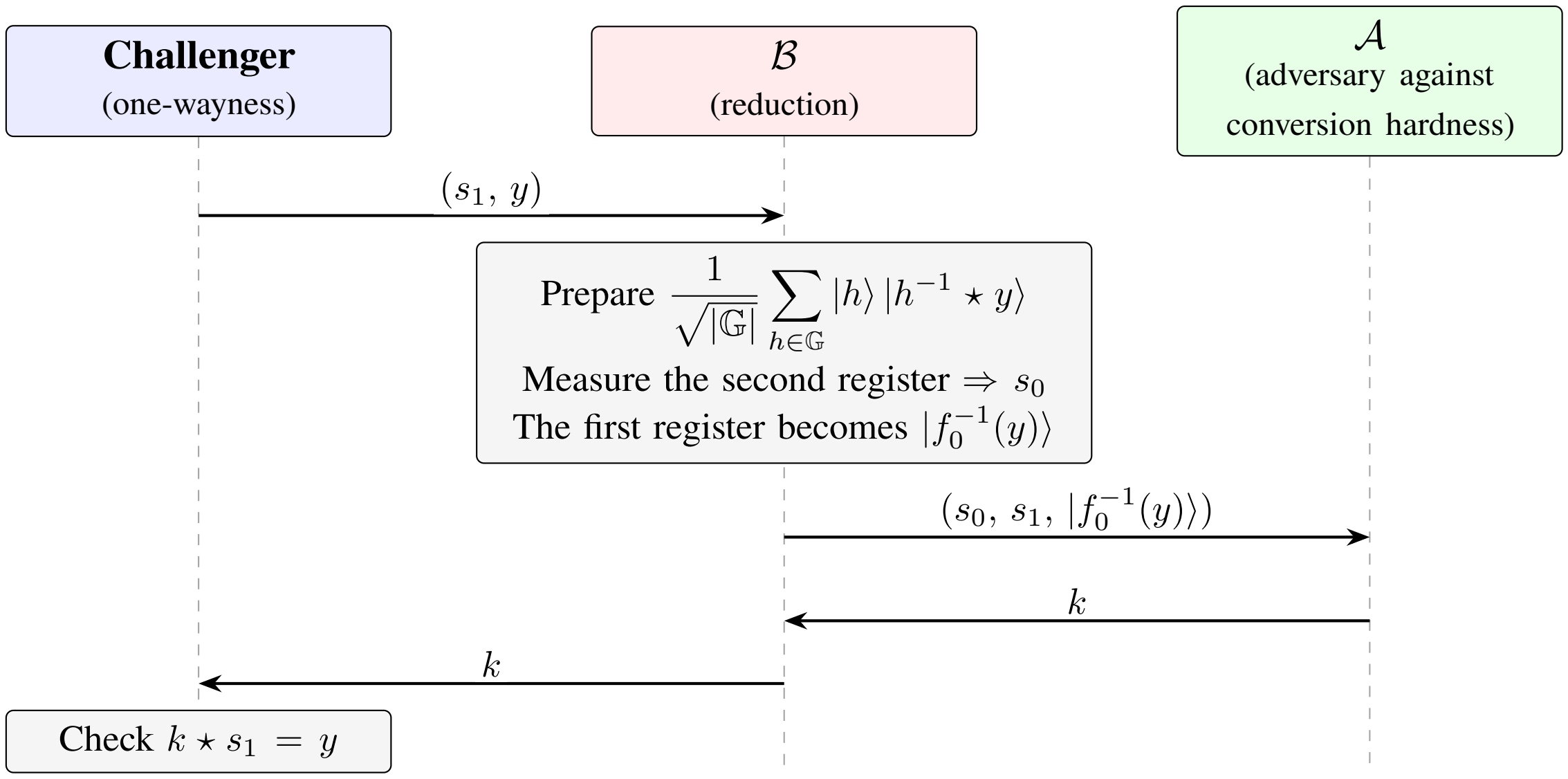
\begin{figure}[t]
 \centering
 \input{fig_overview_reduction}
 \caption{The reduction $\mathcal{B}$ from one-wayness to conversion hardness.}
 \label{fig:overview-reduction}
\end{figure}

This is possible as follows (see \cref{fig:overview-reduction}). $\mathcal{B}$ prepares the uniform superposition over $\mathbb{G}$ and applies $h\mapsto h^{-1}\star y$ to obtain
\begin{align}
 \frac{1}{\sqrt{|\mathbb{G}|}}\sum_{h\in \mathbb{G}}|h\rangle|h^{-1}\star y\rangle .
 \label{eq:overview-reverse}
\end{align}
It then measures the second register. The outcome is $s_0=h_0^{-1}\star y$ for a uniform $h_0\in \mathbb{G}$, so $y=h_0\star s_0$ as desired, and the first register collapses to the uniform superposition of all $h$ with $h^{-1}\star y=s_0$, i.e., with $h\star s_0=y$. This is exactly $|f_0^{-1}(y)\rangle$. Now $\mathcal{B}$ runs the adversary $\mathcal{A}$ on $(s_0,s_1,|f_0^{-1}(y)\rangle)$ and forwards its output $k$. If $\mathcal{A}$ wins, then $k\star s_1=y$, so $\mathcal{B}$ wins.

We can verify that the distribution of $(s_0,s_1,|f_0^{-1}(y)\rangle)$ given to $\mathcal{A}$ by $\mathcal{B}$ is identical to that in the security game of conversion hardness. To show it, we use the orbit--stabilizer theorem (\cref{lem:os}), which says that, for any $s\in \mathbb{S}$ and uniform $g\leftarrow \mathbb{G}$, the point $g\star s$ is uniform over the orbit $\mathbb{G}\star s$. In the security game of conversion hardness, $s_0\leftarrow \mathbb{S}$ falls into an orbit $O$ with probability $|O|/|\mathbb{S}|$ and is uniform over $O$ given $O$. Then $s_1=g\star s_0$ and $y=h_0\star s_0$ with independent $g,h_0\leftarrow \mathbb{G}$ are independent and uniform over $O$. In the reduction, $s_1\leftarrow \mathbb{S}$ falls into an orbit $O$ with probability $|O|/|\mathbb{S}|$ and is uniform over $O$ given $O$. Then $y=g\star s_1$ is uniform over $O$, and $s_0=h_0^{-1}\star y$ with an independent $h_0\leftarrow \mathbb{G}$ is uniform over $O$ and independent of $y$. Hence, in both cases, the triple $(s_0,s_1,y)$ is generated by choosing an orbit $O$ with probability $|O|/|\mathbb{S}|$ and then choosing three independent uniform points of $O$. The two cases differ only in the order in which the three points are generated, which does not affect the distribution.

\paragraph{OSP from abelian OWGAs.}
We next explain the idea behind \cref{thm:informal-osp}. Bartusek and Khurana~\cite{C:BarKhu25} constructed OSP from a claw-state generator (CSG), and a CSG from a TCF. In a CSG, a classical sender interacts with a quantum receiver, after which the receiver holds the state
\begin{align}
 \frac{|0\rangle|\sigma_0\rangle+(-1)^c|1\rangle|\sigma_1\rangle}{\sqrt2}
 \label{eq:overview-csg}
\end{align}
for two strings $\sigma_0,\sigma_1$ and a bit $c$ that the sender knows, while no QPT receiver can output $(\sigma_0,\sigma_1)$. We construct a CSG from an abelian OWGA, with the difference that the phase $(-1)^c$ is replaced by $e^{i\theta}$ for an angle $\theta\in[0,2\pi)$. In other words, in our CSG, the receiver obtains the state
\begin{align}
 \frac{|0\rangle|\sigma_0\rangle+e^{i\theta}|1\rangle|\sigma_1\rangle}{\sqrt2}
 \label{eq:overview-csg-phase}
\end{align}
without knowing $(\sigma_0,\sigma_1)$, and the sender obtains $(\theta,\sigma_0,\sigma_1)$.

Let $(\mathbb{G},\mathbb{S},\star)$ be an abelian OWGA, where $\mathbb{G}$ is written additively. The sender samples $x\leftarrow \mathbb{S}$ and $a\leftarrow \mathbb{G}$, and sends $x$ and $y\coloneqq a\star x$. The receiver prepares
\begin{align}
 \frac{1}{\sqrt{2|\mathbb{G}|}}\sum_{g\in \mathbb{G}}\bigl(|0\rangle|g\rangle|g\star x\rangle+|1\rangle|g\rangle|g\star y\rangle\bigr),
 \label{eq:overview-osp-prepare}
\end{align}
measures the third register, and sends the outcome $z$. The remaining state is, up to normalization,
\begin{align}
 \sum_{g:\,g\star x=z}|0\rangle|g\rangle+\sum_{g:\,g\star y=z}|1\rangle|g\rangle .
 \label{eq:overview-osp-remaining}
\end{align}
In the construction from a TCF~\cite{C:BarKhu25}, each of the two terms contains a single preimage of $z$, and the sender finds the two preimages by using the trapdoor. This does not work here. Each term contains more than one preimage in general, and the sender cannot find any of the preimages, because finding $g$ with $g\star x=z$ is the one-wayness problem.

Our idea is to let the receiver replace $g$ by a string that the sender can compute without knowing $g$.\footnote{This is inspired by the ideas in~\cite{AC:ADMP20,PKC:BMMPRS23,CANS:DOPS20}.} The sender samples $u,t\leftarrow \mathbb{G}$ and sends $U\coloneqq u\star x$ and $V\coloneqq t\star z$. The receiver generates the following state from \cref{eq:overview-osp-remaining}:
\begin{align}
 \sum_{g:\,g\star x=z}|0\rangle|g\rangle|g\star U\rangle+\sum_{g:\,g\star y=z}|1\rangle|g\rangle|(-g)\star V\rangle .
\end{align}
Since $\mathbb{G}$ is abelian,
\begin{align}
 g\star U=u\star(g\star x)=u\star z\ \ \text{if } g\star x=z,
 \qquad
 (-g)\star V=t\star((-g)\star z)=t\star y\ \ \text{if } g\star y=z .
\end{align}
Hence the state is
\begin{align}
 \sum_{g:\,g\star x=z}|0\rangle|g\rangle|\sigma_0\rangle+\sum_{g:\,g\star y=z}|1\rangle|g\rangle|\sigma_1\rangle ,
 \qquad
 \sigma_0\coloneqq u\star z,\quad\sigma_1\coloneqq t\star y ,
\end{align}
and the sender can compute $\sigma_0$ and $\sigma_1$. Since $g\star y=z$ if and only if $(g+a)\star x=z$, this state is equal to
\begin{align}
 \sum_{g:\,g\star x=z}\bigl(|0\rangle|g\rangle|\sigma_0\rangle+|1\rangle|g-a\rangle|\sigma_1\rangle\bigr) .
\end{align}
Finally, the receiver applies the quantum Fourier transform over $\mathbb{G}$ to the second register and measures it. The Fourier transform turns the shift by $-a$ into a phase, so the measurement leaves the state $(|0\rangle|\sigma_0\rangle+e^{i\theta}|1\rangle|\sigma_1\rangle)/\sqrt2$, where $\theta$ is determined by $a$ and the measurement outcome.

The Fourier transform over $\mathbb{G}$, and the computation of $\theta$ by the classical sender, require a decomposition of $\mathbb{G}$ into cyclic groups. However, we do not assume that the structure of $\mathbb{G}$ is known in advance. In the actual protocol, the sender therefore samples random $g_1,\ldots,g_d\in \mathbb{G}$ and $\alpha\in\{0,1\}^d$, sets $a\coloneqq\sum_j\alpha_jg_j$, and sends $g_1,\ldots,g_d$ together with $x$ and $y=a\star x$. Instead of \cref{eq:overview-osp-prepare}, the receiver prepares, up to normalization,
\begin{align}
 \sum_{v\in\{0,\ldots,L-1\}^d}\Bigl(|0\rangle|v\rangle\bigl|\bigl(\textstyle\sum_jv_jg_j\bigr)\star x\bigr\rangle+|1\rangle|v\rangle\bigl|\bigl(\textstyle\sum_jv_jg_j\bigr)\star y\bigr\rangle\Bigr)
\end{align}
for a large integer $L$, and it applies the Fourier transform over $\mathbb{Z}_L^d$ to the register of $v$. Then $\theta$ is determined by $\alpha$ and the measurement outcome.

Since $\theta$ is not restricted to $\{0,\pi\}$, the construction of OSP from a CSG in~\cite{C:BarKhu25} does not apply directly. We therefore modify their construction so that it works for general $\theta$, but what we get from our CSG is then only weak OSP.\footnote{In OSP, the expected fidelity between the receiver's qubit and $H^b|s\rangle$ is at least $1-\mathsf{negl}(\lambda)$ for each $b\in\{0,1\}$. In weak OSP, it is at least $1-\mathsf{negl}(\lambda)$ for $b=0$, but only at least $3/4-\mathsf{negl}(\lambda)$ for $b=1$ (\cref{def:weak-osp}).} We obtain OSP from weak OSP by amplifying correctness with parallel repetition.

It remains to show the security of our CSG. That is, no malicious QPT receiver can output the strings $(\sigma_0,\sigma_1)$ that the sender obtains. Suppose that a malicious QPT receiver $\mathcal{R}^*$ outputs $(\sigma_0,\sigma_1)=(u\star z,t\star y)$. From $\mathcal{R}^*$, we construct an algorithm $\mathcal{B}$ that, given $(x,a\star x,K)$ with $K\in \mathbb{G}\star x$, outputs $a\star K$. Given $U=u\star x$ and $V=t\star z$, $\mathcal{R}^*$ outputs $u\star z$ and $t\star y$, that is, it replaces $x$ by $z$ in $U$, and $z$ by $y$ in $V$. Hence, if $\mathcal{B}$ runs $\mathcal{R}^*$ twice, $\mathcal{B}$ can map $a\star x$ to $a\star K$. Write $K=r\star x$ with $r\in \mathbb{G}$, which $\mathcal{B}$ does not know. First, $\mathcal{B}$ runs $\mathcal{R}^*$ with $U\coloneqq K$ and obtains $r\star z$. Second, $\mathcal{B}$ chooses $q\leftarrow \mathbb{G}$, runs $\mathcal{R}^*$ with $V\coloneqq q\star(r\star z)=(q+r)\star z$, and obtains $(q+r)\star y$, from which it computes $r\star y=a\star K$.

However, $\mathcal{R}^*$ is a quantum algorithm, and $\mathcal{B}$ cannot simply run it twice. We therefore use the rewinding technique of Unruh~\cite{EC:Unruh12}.

Finally, we break one-wayness by using $\mathcal{B}$. For $a_1,a_2\in \mathbb{G}$, running $\mathcal{B}$ on $(x,a_1\star x,K)$ with $K\coloneqq a_2\star x$ gives $a_1\star K=(a_1+a_2)\star x$. Hence $\mathcal{B}$ computes $(a_1+a_2)\star x$ from $a_1\star x$ and $a_2\star x$. Galbraith, Panny, Smith, and Vercauteren~\cite{EPRINT:GPSV18} showed that, with an oracle for this map, a QPT algorithm can find $a'$ with $a'\star x=y$, which breaks one-wayness. There is one obstacle. The algorithm of~\cite{EPRINT:GPSV18} needs an oracle that is correct with overwhelming probability, while $\mathcal{B}$ outputs $a\star K$ only with inverse-polynomial probability, and we cannot check whether its output is correct. We therefore run the above construction with $m$ independent pairs $(u_j,t_j)$ in parallel, so that $\mathcal{B}$ outputs $(a\star K_j)_{j=1}^m$ for $m$ points $K_1,\ldots,K_m$. By placing points whose answers are known at secret random positions among the $m$ points, we detect a wrong output except with probability exponentially small in $m$.\footnote{This check is a variant of the trapdoor test of Duman et al.~\cite{EPRINT:DHKKLR22}, which hides a group-action relation among the inputs and tests whether the answers satisfy the same relation.}

\subsection{Related Works}

\paragraph{Group actions.}
Brassard and Yung~\cite{C:BraYun90} introduced OWGAs. Ji, Qiao, Song, and Yun~\cite{TCC:JQSY19} studied one-wayness and pseudorandomness of group actions on tensors. Alamati, De Feo, Montgomery, and Patranabis~\cite{AC:ADMP20} studied cryptographic applications of group actions under additional algebraic and computational assumptions. Examples of group actions studied in cryptography include abelian actions from isogenies~\cite{EPRINT:Couveignes06,EPRINT:RosSto06,AC:CLMPR18} and non-abelian actions on tensors~\cite{TCC:JQSY19,EC:TDJPQS22}.

\paragraph{QPKE.}
Bacho and Cojocaru~\cite{EPRINT:BacCoj26} constructed QPKE with classical public keys from free OWGAs of $\mathbb{Z}_p^\lambda$ for a prime $p=\mathrm{poly}(\lambda)$. Their actions are abelian and free, whereas our result applies to arbitrary OWGAs, which can be non-abelian and need not be free.

\paragraph{OSP.}
Alamati, Malavolta, and Rahimi~\cite{TCC:AlaMalRah22} constructed weak TCFs from group actions with the ELHS assumption, and Bartusek and Khurana~\cite{C:BarKhu25} showed that weak TCFs imply OSP. It is open whether weak TCFs can be constructed from OWGAs. The OSP protocol obtained from the ELHS assumption has two messages~\cite{C:BarKhu25}, whereas ours has four.
Bacho and Cojocaru~\cite{EPRINT:BacCoj26} constructed two-message \emph{eavesdropper-blind remote state preparation} (EB-RSP) from free OWGAs of $\mathbb{Z}_p^\lambda$ for a prime $p=\mathrm{poly}(\lambda)$. Their protocol hides the phase of the prepared qubit from an external observer of the honest transcript. OSP hides the sender's choice of basis from the receiver itself, even if it is malicious.

\paragraph{Other applications.}
It is known that the following applications can be constructed from OWGAs. Brassard and Yung~\cite{C:BraYun90} constructed one-way functions and claw-free function pairs. Ji, Qiao, Song, and Yun~\cite{TCC:JQSY19} constructed identification schemes and digital signatures in the quantum random oracle model. Hhan, Morimae, and Yamakawa~\cite{EC:HhaMorYam23} constructed STFs that satisfy claw-freeness. Morimae, Poremba, and Yamakawa~\cite{TQC:MorPorYam24} constructed two-tier quantum lightning with classical semi-verification and digital signatures with quantum revocable signing keys from claw-free STFs.

\section{Preliminaries}\label{sec:prelim}

We write $\lambda$ for the security parameter and $\mathsf{negl}$ for a negligible function. PPT and QPT stand for classical probabilistic polynomial time and quantum polynomial time, respectively. All adversaries are non-uniform QPT algorithms with polynomial-size quantum advice depending only on $\lambda$. We often omit $1^\lambda$ from the inputs. For a nonempty finite set $X$, $x\leftarrow X$ means that $x$ is sampled uniformly from $X$, and $|X\rangle\coloneqq |X|^{-1/2}\sum_{x\in X}|x\rangle$. For an algorithm $\mathcal{A}$, $y\leftarrow\mathcal{A}(x)$ means that $\mathcal{A}$ outputs $y$ on input $x$. All samples are independent unless stated otherwise. $H$ denotes the Hadamard gate.

For the definition of group actions, we follow~\cite{TCC:JQSY19,EC:HhaMorYam23}. We consider a family $\{\mathbb{G}_\lambda\}_{\lambda\in\mathbb{N}}$ of finite groups and a family $\{\mathbb{S}_\lambda\}_{\lambda\in\mathbb{N}}$ of nonempty finite sets. When $\lambda$ is fixed, we write $\mathbb{G}$ and $\mathbb{S}$ for $\mathbb{G}_\lambda$ and $\mathbb{S}_\lambda$ for simplicity.

\begin{definition}[Group action with efficient algorithms {\cite{TCC:JQSY19,EC:HhaMorYam23}}]\label{def:action}
A group action of $\mathbb{G}$ on $\mathbb{S}$ is a map $\star:\mathbb{G}\times \mathbb{S}\to \mathbb{S}$ with $e\star s=s$ and $(gh)\star s=g\star(h\star s)$ for all $g,h\in \mathbb{G}$ and $s\in \mathbb{S}$, where $e$ is the identity of $\mathbb{G}$. We require the following.
\begin{itemize}
\item Elements of $\mathbb{G}$ and $\mathbb{S}$ have unique classical representations of polynomial length, and membership in $\mathbb{G}$ and $\mathbb{S}$ is decidable in deterministic classical polynomial time.
\item Multiplication and inversion in $\mathbb{G}$ and the action $\star$ are computable in deterministic classical polynomial time.
\item There are PPT algorithms whose outputs are negligibly close in statistical distance to the uniform distributions over $\mathbb{G}$ and over $\mathbb{S}$.
\item There is a QPT algorithm whose output is negligibly close in trace distance to $|\mathbb{G}\rangle=|\mathbb{G}|^{-1/2}\sum_{g\in\mathbb{G}}|g\rangle$.
\end{itemize}
\end{definition}

In the proofs, we assume exact sampling and exact preparation of $|\mathbb{G}\rangle$. All statements hold with an additive negligible loss under \cref{def:action}.

\begin{definition}[One-wayness {\cite{TCC:JQSY19,EC:HhaMorYam23}}]\label{def:ow}
A group action satisfying \cref{def:action} is a one-way group action (OWGA) if for every QPT adversary $\mathcal{A}$,
\begin{align}
 \Pr\left[k\in \mathbb{G}\ \land\ k\star x=y\ \middle|\
 \begin{array}{l}
 x\leftarrow \mathbb{S},\ g\leftarrow \mathbb{G},\ y\coloneqq g\star x\\
 k\leftarrow\mathcal{A}(1^\lambda,x,y)
 \end{array}\right]\leq\mathsf{negl}(\lambda).
 \label{eq:ow}
\end{align}
\end{definition}

We use the following standard fact.

\begin{lemma}[Orbit--stabilizer theorem {\cite{DumFoo04,TCC:JQSY19}}]\label{lem:os}
Let $s\in \mathbb{S}$ and let $\mathbb{G}\star s\coloneqq\{h\star s:h\in \mathbb{G}\}$ be the orbit of $s$. For every $y\in \mathbb{G}\star s$, we have $\mathbb{G}\star y=\mathbb{G}\star s$, and the number of $h\in \mathbb{G}$ with $h\star s=y$ is $|\mathbb{G}|/|\mathbb{G}\star s|$. In particular, $h\star s$ for $h\leftarrow \mathbb{G}$ is uniform over $\mathbb{G}\star s$.
\end{lemma}

\section{QPKE from OWGAs}\label{sec:conversion}

\subsection{Definitions}

We first define QPKE with classical keys and quantum ciphertexts.

\begin{definition}[QPKE with classical keys and quantum ciphertexts]\label{def:qpke}
A QPKE scheme for one-bit messages with classical public and secret keys and quantum ciphertexts consists of three algorithms $(\mathsf{KeyGen},\mathsf{Enc},\mathsf{Dec})$.
\begin{itemize}
 \item $\mathsf{KeyGen}(1^\lambda)$ is a PPT algorithm that outputs a classical public key $\mathsf{pk}$ and a classical secret key $\mathsf{sk}$.
 \item $\mathsf{Enc}(\mathsf{pk},m)$ is a QPT algorithm that encrypts a bit $m$ into a quantum ciphertext $\mathsf{ct}$.
 \item $\mathsf{Dec}(\mathsf{sk},\mathsf{ct})$ is a QPT algorithm that outputs a bit $m'$.
\end{itemize}
We require the following two properties.

\paragraph{Correctness.}
For every $m\in\{0,1\}$,
\begin{align}
 \Pr\left[\mathsf{Dec}(\mathsf{sk},\mathsf{ct})=m\ \middle|\
 \begin{array}{l}
 (\mathsf{pk},\mathsf{sk})\leftarrow\mathsf{KeyGen}(1^\lambda)\\
 \mathsf{ct}\leftarrow\mathsf{Enc}(\mathsf{pk},m)
 \end{array}\right]\geq 1-\mathsf{negl}(\lambda).
 \label{eq:correct}
\end{align}

\paragraph{IND-CPA security.}
For every QPT adversary $\mathcal{A}$,
\begin{align}
 \left|\,
 \begin{aligned}
 &\Pr\left[1\leftarrow\mathcal{A}(1^\lambda,\mathsf{pk},\mathsf{ct})\ \middle|\
 \begin{array}{l}
 (\mathsf{pk},\mathsf{sk})\leftarrow\mathsf{KeyGen}(1^\lambda)\\
 \mathsf{ct}\leftarrow\mathsf{Enc}(\mathsf{pk},0)
 \end{array}\right]\\
 &\quad-\Pr\left[1\leftarrow\mathcal{A}(1^\lambda,\mathsf{pk},\mathsf{ct})\ \middle|\
 \begin{array}{l}
 (\mathsf{pk},\mathsf{sk})\leftarrow\mathsf{KeyGen}(1^\lambda)\\
 \mathsf{ct}\leftarrow\mathsf{Enc}(\mathsf{pk},1)
 \end{array}\right]
 \end{aligned}
 \,\right|
 \leq\mathsf{negl}(\lambda).
 \label{eq:accept}
\end{align}
\end{definition}

We recall swap-trapdoor function pairs and conversion hardness from~\cite{EC:HhaMorYam23}.

\begin{definition}[Swap-trapdoor function pair {\cite{EC:HhaMorYam23}}]\label{def:stf}
A swap-trapdoor function pair (STF) consists of three algorithms $(\mathsf{Setup},\mathsf{Eval},\mathsf{Swap})$.
\begin{itemize}
 \item $\mathsf{Setup}(1^\lambda)$ is a PPT algorithm that outputs a public parameter $\mathsf{pp}$ and a trapdoor $\mathsf{td}$. The public parameter $\mathsf{pp}$ specifies two functions $f_0,f_1:X\to Y$.
 \item $\mathsf{Eval}(\mathsf{pp},b,x)$ is a deterministic classical polynomial-time algorithm that outputs $f_b(x)$.
 \item $\mathsf{Swap}(\mathsf{td},b,x)$ is a deterministic classical polynomial-time algorithm that outputs $x'\in X$ with $f_{b\oplus1}(x')=f_b(x)$ and $\mathsf{Swap}(\mathsf{td},b\oplus1,x')=x$.
\end{itemize}
We also require a PPT algorithm that samples a uniform element of $X$ and a QPT algorithm that prepares $|X\rangle$, up to negligible errors.
\end{definition}

\begin{definition}[Conversion hardness {\cite{EC:HhaMorYam23}}]\label{def:ch}
An STF satisfies conversion hardness if for every QPT adversary $\mathcal{A}$,
\begin{align}
 \Pr\left[x_1\in X\ \land\ f_1(x_1)=y\ \middle|\
 \begin{array}{l}
 (\mathsf{pp},\mathsf{td})\leftarrow\mathsf{Setup}(1^\lambda),\ x_0\leftarrow X,\ y\coloneqq f_0(x_0)\\
 x_1\leftarrow\mathcal{A}(1^\lambda,\mathsf{pp},|f_0^{-1}(y)\rangle)
 \end{array}\right]\leq\mathsf{negl}(\lambda).
 \label{eq:ch}
\end{align}
\end{definition}

\subsection{Conversion Hardness from One-Wayness}

\begin{theorem}[\Cref{lem:stf}, restated]\label{thm:conversion}
If OWGAs exist, then there exists an STF that satisfies conversion hardness.
\end{theorem}

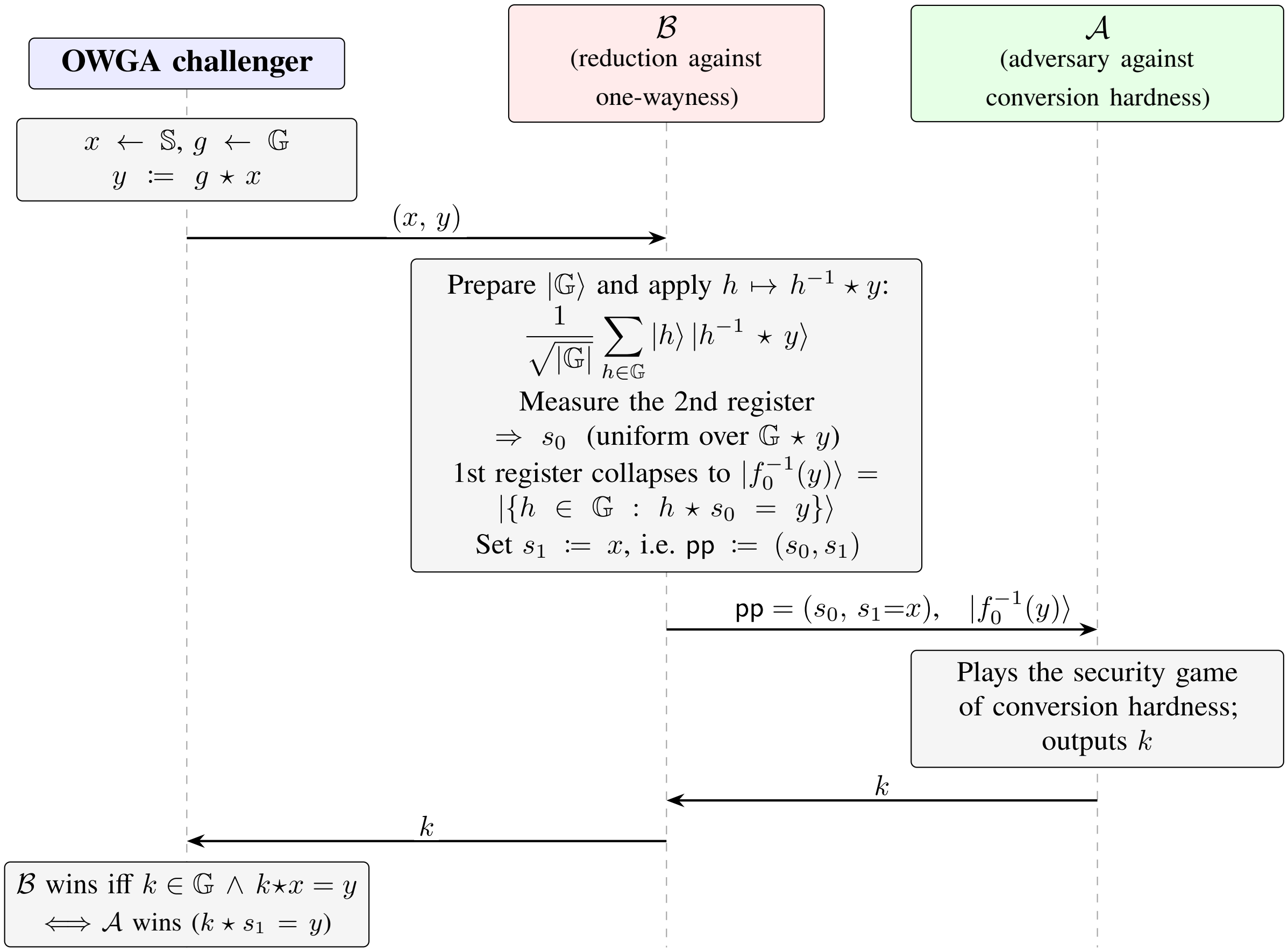
\begin{figure}[H]
 \centering
 \newcommand{\figdefow}{\cref{def:ow}}
 \newcommand{\figdefch}{\cref{def:ch}}
 \input{fig_reduction}
 \caption{The reduction in the proof of \cref{thm:conversion}.}
 \label{fig:reduction}
\end{figure}

\begin{proof}
Let $(\mathbb{G},\mathbb{S},\star)$ be an OWGA. We use the STF of~\cite{EC:HhaMorYam23}, which is constructed as follows. $\mathsf{Setup}(1^\lambda)$ samples $s_0\leftarrow \mathbb{S}$ and $g\leftarrow \mathbb{G}$, sets $s_1\coloneqq g\star s_0$, and outputs $\mathsf{pp}\coloneqq(s_0,s_1)$ and $\mathsf{td}\coloneqq g$. Set $X\coloneqq\mathbb{G}$, $Y\coloneqq\mathbb{S}$, and $f_i(h)\coloneqq h\star s_i$ for $i\in\{0,1\}$. For every $h\in \mathbb{G}$,
\begin{align}
 f_1(h)=h\star s_1=(hg)\star s_0=f_0(hg).
 \label{eq:swap}
\end{align}
Hence, if we define $\mathsf{Swap}(g,1,h)\coloneqq hg$ and $\mathsf{Swap}(g,0,h)\coloneqq hg^{-1}$, then $\mathsf{Swap}$ satisfies the requirements of \cref{def:stf}. The sampling and superposition requirements follow from \cref{def:action}. It remains to show conversion hardness.

For this STF, the security game of conversion hardness (\cref{def:ch}) reads as follows.
\begin{enumerate}
 \item Sample $s_0\leftarrow \mathbb{S}$ and $g,h_0\leftarrow \mathbb{G}$. Set $s_1\coloneqq g\star s_0$ and $y\coloneqq h_0\star s_0$.
 \item Run $k\leftarrow\mathcal{A}(1^\lambda,s_0,s_1,|f_0^{-1}(y)\rangle)$, where $f_0^{-1}(y)=\{h\in \mathbb{G}:h\star s_0=y\}$.
 \item $\mathcal{A}$ wins if $k\in \mathbb{G}$ and $k\star s_1=y$.
\end{enumerate}
From $\mathcal{A}$, we construct a QPT adversary $\mathcal{B}$ against one-wayness (see \cref{fig:reduction}). On input $(1^\lambda,x,y)$, where $x\leftarrow\mathbb{S}$, $g\leftarrow\mathbb{G}$, and $y\coloneqq g\star x$, $\mathcal{B}$ proceeds as follows.
\begin{enumerate}
 \item Prepare $|\mathbb{G}\rangle$ and coherently apply $h\mapsto h^{-1}\star y$ to obtain
 \begin{align}
 \begin{split}
 \frac{1}{\sqrt{|\mathbb{G}|}}\sum_{h\in \mathbb{G}}|h\rangle|h^{-1}\star y\rangle
 &=\frac{1}{\sqrt{|\mathbb{G}|}}\sum_{s\in \mathbb{G}\star y}\Bigl(\sum_{h\in \mathbb{G}:\,h\star s=y}|h\rangle\Bigr)|s\rangle\\
 &=\frac{1}{\sqrt{|\mathbb{G}\star y|}}\sum_{s\in \mathbb{G}\star y}|\{h\in \mathbb{G}:h\star s=y\}\rangle|s\rangle,
 \end{split}
 \label{eq:reverse}
 \end{align}
 where the first equality holds since $h^{-1}\star y=s$ if and only if $h\star s=y$, and the second equality holds since, for every $s\in \mathbb{G}\star y$, we have $\mathbb{G}\star s=\mathbb{G}\star y$, and the number of $h\in \mathbb{G}$ with $h\star s=y$ is $|\mathbb{G}|/|\mathbb{G}\star s|=|\mathbb{G}|/|\mathbb{G}\star y|$ by \cref{lem:os}.
 \item Measure the second register to obtain $s_0$. By \cref{eq:reverse}, $s_0$ is uniform over $\mathbb{G}\star y$ and the first register collapses to $|\{h\in \mathbb{G}:h\star s_0=y\}\rangle=|f_0^{-1}(y)\rangle$.
 \item Run $k\leftarrow\mathcal{A}(1^\lambda,s_0,x,|f_0^{-1}(y)\rangle)$ and output $k$.
\end{enumerate}

We show that the view of $\mathcal{A}$ when run by $\mathcal{B}$ is identical to its view in the security game of conversion hardness. In the security game of conversion hardness, $\mathcal{A}$ receives $(s_0,s_1,|f_0^{-1}(y)\rangle)$, where $s_0\leftarrow \mathbb{S}$, $g,h_0\leftarrow \mathbb{G}$, $s_1\coloneqq g\star s_0$, and $y\coloneqq h_0\star s_0$. When run by $\mathcal{B}$, $\mathcal{A}$ receives $(s_0,x,|f_0^{-1}(y)\rangle)$, where $(x,y)$ is generated by the one-wayness challenger and $s_0$ by $\mathcal{B}$. Since $|f_0^{-1}(y)\rangle$ is determined by $(s_0,y)$, it suffices to show that $(s_0,s_1,y)$ in the former and $(s_0,x,y)$ in the latter are identically distributed. In the security game of conversion hardness, $s_0$ is uniform over $\mathbb{S}$, and given $s_0$, the elements $s_1=g\star s_0$ and $y=h_0\star s_0$ are independent and uniform over $\mathbb{G}\star s_0$ by \cref{lem:os}. Hence $s_1,y\in \mathbb{G}\star s_0$, so $\mathbb{G}\star s_1=\mathbb{G}\star y=\mathbb{G}\star s_0$ by \cref{lem:os}, i.e., $(s_0,s_1,y)$ always lies in $T\coloneqq\{(a,b,c)\in \mathbb{S}^3: \mathbb{G}\star a=\mathbb{G}\star b=\mathbb{G}\star c\}$, and for every $(a,b,c)\in T$,
\begin{align}
 \Pr[(s_0,s_1,y)=(a,b,c)]=\frac{1}{|\mathbb{S}|}\cdot\frac{1}{|\mathbb{G}\star a|}\cdot\frac{1}{|\mathbb{G}\star a|}.
 \label{eq:dist-exp}
\end{align}
When run by $\mathcal{B}$, $x$ is uniform over $\mathbb{S}$, $y=g\star x$ is uniform over $\mathbb{G}\star x$ by \cref{lem:os}, and given $(x,y)$, $s_0$ is uniform over $\mathbb{G}\star y$ by \cref{eq:reverse}. Hence $y\in \mathbb{G}\star x$ and $s_0\in \mathbb{G}\star y$, so $\mathbb{G}\star y=\mathbb{G}\star x$ and $\mathbb{G}\star s_0=\mathbb{G}\star y$ by \cref{lem:os}, i.e., $(s_0,x,y)$ also always lies in $T$, and for every $(a,b,c)\in T$,
\begin{align}
 \Pr[(s_0,x,y)=(a,b,c)]=\frac{1}{|\mathbb{S}|}\cdot\frac{1}{|\mathbb{G}\star b|}\cdot\frac{1}{|\mathbb{G}\star c|}.
 \label{eq:dist-B}
\end{align}
Since $\mathbb{G}\star a=\mathbb{G}\star b=\mathbb{G}\star c$ for every $(a,b,c)\in T$, the right-hand sides of \cref{eq:dist-exp,eq:dist-B} coincide. Therefore the two tuples are identically distributed, and so are the views of $\mathcal{A}$ in the two cases. Finally, $\mathcal{A}$ wins if and only if $k\in \mathbb{G}$ and $k\star x=y$, i.e., if and only if $\mathcal{B}$ wins. Therefore the two success probabilities coincide, and conversion hardness follows from the one-wayness of the group action.
\end{proof}

\input{sec_osp_v3}

\paragraph{Acknowledgements.}
TM is supported by JST CREST JPMJCR23I3, JST FOREST, MEXT QLEAP, and the Grant-in-Aid for Scientific Research (A) No.22H00522.

\paragraph{AI disclosure.}
The author used Claude Fable 5.2 and OpenAI GPT-6.2 Astra for writing proofs and texts. All results were verified by the author, who takes full responsibility for the content.

\pdfbookmark[1]{References}{refs}

\end{document}

%% file: fig_overview_reduction.tex
\begin{tikzpicture}[
  >={Stealth[length=2.2mm]},
  font=\small,
  lane/.style={draw=none, font=\normalsize\bfseries, align=center},
  box/.style={draw, rounded corners=2pt, fill=gray!8, align=center, inner sep=4pt},
  msg/.style={->, thick},
  lbl/.style={fill=white, inner sep=1.5pt, align=center},
  life/.style={dashed, gray!70, thin}
]
  \coordinate (C) at (0,0);
  \coordinate (B) at (5.6,0);
  \coordinate (A) at (11.2,0);

  \node[lane, box, fill=blue!8, text width=3.4cm]   (hC) at (C)
    {Challenger\\[-1pt]\footnotesize\mdseries(one-wayness)};
  \node[lane, box, fill=red!8, text width=3.4cm]    (hB) at (B)
    {$\mathcal{B}$\\[-1pt]\footnotesize\mdseries(reduction)};
  \node[lane, box, fill=green!10, text width=3.4cm] (hA) at (A)
    {$\mathcal{A}$\\[-1pt]\footnotesize\mdseries(adversary against\\conversion hardness)};

  \coordinate (y1) at ($(hC.south)+(0,-0.75)$);
  \draw[msg] (C |- y1) -- node[lbl, above] {$(s_1,\,y)$} (B |- y1);

  \node[box, text width=5.6cm, anchor=north] (b1) at ($(B |- y1)+(0,-0.25)$)
    {Prepare
     $\dfrac{1}{\sqrt{|\mathbb{G}|}}\displaystyle\sum_{h\in \mathbb{G}}|h\rangle\,|h^{-1}\star y\rangle$\\[2pt]
     Measure the second register $\Rightarrow s_0$\\[1pt]
     The first register becomes $|f_0^{-1}(y)\rangle$};

  \coordinate (y2) at ($(b1.south)+(0,-0.7)$);
  \draw[msg] (B |- y2) -- node[lbl, above] {$(s_0,\,s_1,\,|f_0^{-1}(y)\rangle)$} (A |- y2);

  \coordinate (y3) at ($(y2)+(0,-0.8)$);
  \draw[msg] (A |- y3) -- node[lbl, above] {$k$} (B |- y3);

  \coordinate (y4) at ($(y3)+(0,-0.6)$);
  \draw[msg] (B |- y4) -- node[lbl, above] {$k$} (C |- y4);

  \node[box, text width=3.4cm, anchor=north] (c2) at ($(C |- y4)+(0,-0.25)$)
    {Check $k\star s_1=y$};

  \begin{scope}[on background layer]
    \foreach \h in {hC,hB,hA} {
      \draw[life] (\h.south) -- (\h.south |- c2.south);
    }
  \end{scope}
\end{tikzpicture}

%% file: fig_reduction.tex
\providecommand{\figdefow}{Def.~2.2}
\providecommand{\figdefch}{Def.~3.2}
\begin{tikzpicture}[
  >={Stealth[length=2.2mm]},
  font=\small,
  lane/.style={draw=none, font=\normalsize\bfseries, align=center},
  box/.style={draw, rounded corners=2pt, fill=gray!8, align=center, inner sep=4pt},
  msg/.style={->, thick},
  lbl/.style={fill=white, inner sep=1.5pt, align=center},
  life/.style={dashed, gray!70, thin}
]
  \coordinate (C) at (0,0);
  \coordinate (B) at (5.9,0);
  \coordinate (A) at (11.2,0);

  \node[lane, box, fill=blue!8, text width=3.6cm]   (hC) at (C)
    {OWGA challenger};
  \node[lane, box, fill=red!8, text width=3.6cm]    (hB) at (B)
    {$\mathcal{B}$\\[-1pt]\footnotesize\mdseries(reduction against\\one-wayness)};
  \node[lane, box, fill=green!10, text width=4.3cm] (hA) at (A)
    {$\mathcal{A}$\\[-1pt]\footnotesize\mdseries(adversary against\\conversion hardness)};

  \node[box, text width=3.9cm, below=0.35 of hC] (c1)
    {$x\leftarrow \mathbb{S}$,\ $g\leftarrow \mathbb{G}$\\ $y\coloneqq g\star x$};

  \coordinate (y2) at ($(c1.south)+(0,-0.45)$);
  \draw[msg] (C |- y2) -- node[lbl, above] {$(x,\,y)$} (B |- y2);

  \node[box, text width=6.0cm, anchor=north] (b1) at ($(B |- y2)+(0,-0.25)$)
    {Prepare $|\mathbb{G}\rangle$ and apply $h\mapsto h^{-1}\star y$:\\[1pt]
     $\dfrac{1}{\sqrt{|\mathbb{G}|}}\displaystyle\sum_{h\in \mathbb{G}}|h\rangle\,|h^{-1}\star y\rangle$\\[2pt]
     Measure the 2nd register $\Rightarrow s_0$ \ (uniform over $\mathbb{G}\star y$)\\[1pt]
     1st register collapses to
     $|f_0^{-1}(y)\rangle=|\{h\in \mathbb{G}:h\star s_0=y\}\rangle$\\[1pt]
     Set $s_1\coloneqq x$, i.e.\ $\mathsf{pp}\coloneqq(s_0,s_1)$};

  \coordinate (y4) at ($(b1.south)+(0,-0.7)$);
  \draw[msg] (B |- y4) -- node[lbl, above, pos=0.55] {$\mathsf{pp}=(s_0,\,s_1{=}x)$,\quad $|f_0^{-1}(y)\rangle$} (A |- y4);

  \node[box, text width=4.3cm, anchor=north] (a1) at ($(A |- y4)+(0,-0.25)$)
    {Plays the security game\\ of conversion hardness;\\ outputs $k$};

  \coordinate (y6) at ($(a1.south)+(0,-0.4)$);
  \draw[msg] (A |- y6) -- node[lbl, above] {$k$} (B |- y6);

  \coordinate (y7) at ($(y6)+(0,-0.5)$);
  \draw[msg] (B |- y7) -- node[lbl, above] {$k$} (C |- y7);

  \node[box, text width=4.2cm, anchor=north] (c2) at ($(C |- y7)+(0,-0.25)$)
    {$\mathcal{B}$ wins iff $k\in \mathbb{G}\ \land\ k\star x=y$\\[1pt]
     \footnotesize$\Longleftrightarrow$ $\mathcal{A}$ wins ($k\star s_1=y$)};

  \begin{scope}[on background layer]
    \foreach \h in {hC,hB,hA} {
      \draw[life] (\h.south) -- (\h.south |- c2.south);
    }
  \end{scope}
\end{tikzpicture}

%% file: sec_osp_v3.tex
\providecommand{\OSPusesUnruh}{}
\section{OSP from Abelian OWGAs}\label{sec:osp}

\subsection{Definitions and Main Theorem}

\begin{definition}[Oblivious state preparation {\cite{C:BarKhu25}}]\label{def:osp}
An oblivious state preparation (OSP) protocol consists of a classical PPT sender $\mathcal{S}$ with input $b\in\{0,1\}$ and a QPT receiver $\mathcal{R}$ with no input, both given $1^\lambda$. They exchange classical messages. $\mathcal{S}$ outputs a bit $s$, and $\mathcal{R}$ outputs a qubit. We require the following properties.
\begin{itemize}
 \item \textbf{Correctness.} For each $b\in\{0,1\}$, in an honest execution, $\mathcal{S}$ outputs a bit $s$, and the state $\rho$ of the qubit output by $\mathcal{R}$ satisfies
 \begin{align}
 \mathbb{E}\bigl[\langle s|H^b\rho H^b|s\rangle\bigr]\geq1-\mathsf{negl}(\lambda),
 \label{eq:osp-correctness}
 \end{align}
 where the expectation is over the execution.
 \item \textbf{Basis hiding.} For every non-uniform QPT receiver $\mathcal{R}^*$ with polynomial-size quantum advice,
 \begin{align}
 \bigl|\Pr[\mathcal{R}^*\text{ outputs }1\mid b=0]-\Pr[\mathcal{R}^*\text{ outputs }1\mid b=1]\bigr|
 \leq\mathsf{negl}(\lambda).
 \end{align}
\end{itemize}
\end{definition}

\begin{definition}[Weak OSP]\label{def:weak-osp}
A weak OSP protocol is defined as in \cref{def:osp}, except that correctness is replaced by the following property.
\begin{itemize}
 \item \textbf{Weak correctness.} For each $b\in\{0,1\}$, in an honest execution, $\mathcal{S}$ outputs a bit $s$, and the state $\rho$ of the qubit output by $\mathcal{R}$ satisfies
 \begin{align}
 \mathbb{E}\bigl[\langle s|H^b\rho H^b|s\rangle\bigr]\geq
 \begin{cases}
 1-\mathsf{negl}(\lambda) & \text{if } b=0,\\
 3/4-\mathsf{negl}(\lambda) & \text{if } b=1,
 \end{cases}
 \label{eq:weak-correctness}
 \end{align}
 where the expectation is over the execution.
\end{itemize}
\end{definition}

\begin{lemma}[Amplification]\label{lem:amplify}
If there is an $r$-message weak OSP protocol whose last message is sent by the receiver, then there is an $r$-message OSP protocol.
\end{lemma}

We prove \cref{lem:amplify} in \cref{sec:osp-amplify}.

Bartusek and Khurana~\cite{C:BarKhu25} introduced the notion of a claw-state generator (CSG) and showed that it implies OSP. We define the following generalization of a CSG, in which the phase $\pm1$ is replaced by an arbitrary angle.

\begin{definition}[Claw-state generator with phase]\label{def:csg}
A claw-state generator (CSG) with phase consists of a classical PPT sender $\mathcal{S}$ and a QPT receiver $\mathcal{R}$, both given $1^\lambda$, who exchange classical messages. $\mathcal{S}$ outputs two strings $\sigma_0,\sigma_1\in\{0,1\}^n$ and an angle $\theta\in[0,2\pi)$ that is a rational multiple of $\pi$ with polynomial bit length. $\mathcal{R}$ outputs a state on a qubit register $\mathbf{A}$ and an $n$-qubit register $\mathbf{X}$. We require the following properties.
\begin{itemize}
 \item \textbf{Correctness.} In an honest execution, the state $\rho$ output by $\mathcal{R}$ satisfies
 \begin{align}
 \mathbb{E}\bigl[\langle\psi|\rho|\psi\rangle\bigr]\geq1-\mathsf{negl}(\lambda),
 \qquad
 |\psi\rangle\coloneqq\frac{|0\rangle_{\mathbf{A}}|\sigma_0\rangle_{\mathbf{X}}+e^{i\theta}|1\rangle_{\mathbf{A}}|\sigma_1\rangle_{\mathbf{X}}}{\sqrt2},
 \label{eq:csg-correctness}
 \end{align}
 where the expectation is over the execution.
 \item \textbf{Search security.} For every non-uniform QPT receiver $\mathcal{R}^*$ with polynomial-size quantum advice, consider an execution between the honest sender $\mathcal{S}$ and $\mathcal{R}^*$, and let $(\sigma_0,\sigma_1)$ be the strings output by $\mathcal{S}$. The probability that $\mathcal{R}^*$ outputs $(\sigma_0,\sigma_1)$ is $\mathsf{negl}(\lambda)$.
\end{itemize}
\end{definition}

We show that weak OSP can be constructed from a CSG with phase.

\begin{theorem}\label{thm:csg-to-osp}
If there is an $r$-message CSG with phase, then there is an $(r+2)$-message weak OSP protocol whose last message is sent by the receiver.
\end{theorem}

We prove \cref{thm:csg-to-osp} in \cref{sec:csg-to-osp}. We then construct a CSG with phase from abelian OWGAs.

\begin{theorem}\label{thm:csg}
If abelian OWGAs exist, then there is a four-message CSG with phase.
\end{theorem}

We prove \cref{thm:csg} in \cref{sec:csg-protocol,sec:osp-batch,sec:osp-inversion}.

Composing \cref{thm:csg-to-osp,thm:csg} gives a six-message weak OSP protocol. However, we can actually construct a four-message weak OSP protocol, because in the CSG of \cref{thm:csg} the sender already knows $\sigma_0,\sigma_1$ when it sends its last message, and hence the two messages added in \cref{thm:csg-to-osp} can be sent together with the last two messages of the CSG.

\begin{theorem}\label{thm:weak}
If abelian OWGAs exist, then there is a four-message weak OSP protocol whose last message is sent by the receiver.
\end{theorem}

\Cref{lem:amplify,thm:weak} give the following theorem.

\begin{theorem}[\Cref{thm:informal-osp}, restated]\label{thm:osp}
If abelian OWGAs exist, then four-message OSP exists.
\end{theorem}

\subsection{Amplification}\label{sec:osp-amplify}

\begin{proof}[Proof of \cref{lem:amplify}]
Let $\Pi$ be an $r$-message weak OSP protocol whose last message is sent by the receiver $\mathcal{R}$, and let $N\coloneqq2\lambda+1$. The amplified protocol runs $N$ executions of $\Pi$ in parallel, with the same $b$ and independent coins. In each round, the $N$ messages of that round are sent together. For $q=1,\ldots,N$, let $\mathbf{Q}_q$ denote the register holding the output qubit of $\mathcal{R}$ in execution $q$, and let $s_q$ denote the output of the sender $\mathcal{S}$ in execution $q$. Before sending the last message, $\mathcal{R}$ applies, for each $q=2,\ldots,N$, a CNOT with control $\mathbf{Q}_q$ and target $\mathbf{Q}_1$, measures $\mathbf{Q}_2,\ldots,\mathbf{Q}_N$ in the Hadamard basis, obtains outcomes $p_2,\ldots,p_N$, and appends them to the last message. The qubit in $\mathbf{Q}_1$ is the output of $\mathcal{R}$. $\mathcal{S}$ outputs
\begin{align}
 s\coloneqq
 \begin{cases}
 \displaystyle\bigoplus_{q=1}^N s_q & \text{if } b=0,\\
 \mathrm{Maj}(s_1,s_2\oplus p_2,\ldots,s_N\oplus p_N) & \text{if } b=1 ,
 \end{cases}
 \label{eq:osp-out}
\end{align}
where $\mathrm{Maj}$ denotes the majority.

\paragraph{Basis hiding.}
Consider $N+1$ hybrids in which the first $q$ executions use $b=1$ and the others use $b=0$, for $q=0,\ldots,N$. A receiver with distinguishing advantage $\varepsilon_{\mathrm{full}}$ against the amplified protocol distinguishes at least one pair of adjacent hybrids with advantage at least $\varepsilon_{\mathrm{full}}/N$. Simulating $\mathcal{S}$ in the other $N-1$ executions locally, it gives a receiver against $\Pi$ with the same advantage. Hence $\varepsilon_{\mathrm{full}}\leq N\cdot\mathsf{negl}(\lambda)$.

\paragraph{Correctness.}
For $q=1,\ldots,N$, let $\rho_q$ denote the state of $\mathbf{Q}_q$ after execution $q$, conditioned on the transcript and the coins of $\mathcal{S}$ in that execution. Since the executions are independent, the joint state of $\mathbf{Q}_1,\ldots,\mathbf{Q}_N$ before the CNOTs is $\rho_1\otimes\cdots\otimes\rho_N$.

\emph{The case $b=0$.} Let $\Lambda$ denote the CNOTs, which map $|s_1,\ldots,s_N\rangle$ to $|s_1\oplus\cdots\oplus s_N\rangle|s_2,\ldots,s_N\rangle$. The final state $\rho$ of $\mathbf{Q}_1$ is obtained from $\tau\coloneqq\Lambda(\rho_1\otimes\cdots\otimes\rho_N)\Lambda^\dagger$ by measuring and discarding $\mathbf{Q}_2,\ldots,\mathbf{Q}_N$, that is, $\rho=\mathrm{Tr}_{2,\ldots,N}(\tau)$. With $s=s_1\oplus\cdots\oplus s_N$,
\begin{align}
 \begin{split}
 \langle s|\rho|s\rangle
 &=\sum_{z\in\{0,1\}^{N-1}}\langle s,z|\tau|s,z\rangle
 \geq\langle s,s_2,\ldots,s_N|\tau|s,s_2,\ldots,s_N\rangle\\
 &=\langle s_1,\ldots,s_N|\rho_1\otimes\cdots\otimes\rho_N|s_1,\ldots,s_N\rangle
 =\prod_{q=1}^N\langle s_q|\rho_q|s_q\rangle .
 \end{split}
 \label{eq:osp-fidelity-product}
\end{align}
Taking the expectation of both sides of \cref{eq:osp-fidelity-product} over the execution, the left-hand side of \cref{eq:osp-correctness} is at least
\begin{align}
 \mathbb{E}\Bigl[\prod_{q=1}^N\langle s_q|\rho_q|s_q\rangle\Bigr]
 =\prod_{q=1}^N\mathbb{E}\bigl[\langle s_q|\rho_q|s_q\rangle\bigr]
 \geq(1-\mathsf{negl}(\lambda))^N
 \geq1-N\cdot\mathsf{negl}(\lambda),
\end{align}
where the equality uses the independence of the executions and the first inequality uses \cref{eq:weak-correctness}.

\emph{The case $b=1$.} In the analysis we may replace each $\rho_q$ by its diagonal part in the Hadamard basis,
\begin{align}
 (1-\varepsilon_q)\,H|s_q\rangle\langle s_q|H+\varepsilon_q\,H|s_q\oplus1\rangle\langle s_q\oplus1|H ,
 \label{eq:osp-diag}
\end{align}
where $\mathbb{E}[\varepsilon_q]\leq1/4+\mathsf{negl}(\lambda)$ by \cref{eq:weak-correctness}. This is justified as follows. All measurements in the rest of the protocol are in the Hadamard basis, and the CNOTs map the Hadamard basis of $\mathbf{Q}_1,\ldots,\mathbf{Q}_N$ to itself, since a CNOT with control on the second qubit and target on the first maps $H^{\otimes2}|Y_1,Y_2\rangle$ to $H^{\otimes2}|Y_1,Y_1\oplus Y_2\rangle$. After the replacement, the joint state of $\mathbf{Q}_1,\ldots,\mathbf{Q}_N$ before the CNOTs is
\begin{align}
 \sum_{Y\in\{0,1\}^N}\pi(Y)\,H^{\otimes N}|Y\rangle\langle Y|H^{\otimes N},
 \qquad
 \pi(Y)\coloneqq\prod_{q:\,Y_q=s_q}(1-\varepsilon_q)\prod_{q:\,Y_q\neq s_q}\varepsilon_q ,
 \label{eq:osp-mixture}
\end{align}
and the CNOTs map it to
\begin{align}
 \sum_{Y\in\{0,1\}^N}\pi(Y)\,H^{\otimes N}|Y'\rangle\langle Y'|H^{\otimes N},
 \qquad
 Y'\coloneqq(Y_1,\,Y_2\oplus Y_1,\ldots,Y_N\oplus Y_1).
 \label{eq:osp-after-cnot}
\end{align}
Hence measuring $\mathbf{Q}_1,\ldots,\mathbf{Q}_N$ in the Hadamard basis gives the outcome $Y_1$ for $\mathbf{Q}_1$ and $p_q=Y_q\oplus Y_1$ for $\mathbf{Q}_q$ with $q\geq2$, where $Y=(Y_1,\ldots,Y_N)$ is distributed according to $\pi$. Each of $s_1$ and $s_q\oplus p_q=s_q\oplus Y_q\oplus Y_1$ for $q\geq2$ equals $Y_1$ exactly when $s_q=Y_q$. Under $\pi$, the events $s_q=Y_q$ are independent with probabilities $1-\varepsilon_q$, and since the executions are independent, they are independent over the whole experiment with probabilities $1-\mathbb{E}[\varepsilon_q]\geq3/4-\mathsf{negl}(\lambda)$. Since $N$ is odd, the majority $s$ of the $N$ bits $s_1,s_2\oplus p_2,\ldots,s_N\oplus p_N$ differs from $Y_1$ exactly when at most $N/2$ of the events $s_q=Y_q$ occur. By Hoeffding's inequality, this has probability at most $\exp(-2N(1/4-\mathsf{negl}(\lambda))^2)\leq e^{-N/8}+\mathsf{negl}(\lambda)$. Since the left-hand side of \cref{eq:osp-correctness} is the probability that $Y_1$ equals the output $s$, this proves \cref{eq:osp-correctness}.
\end{proof}

\subsection{Weak OSP from Claw-State Generators}\label{sec:csg-to-osp}

In this subsection we prove \cref{thm:csg-to-osp}. Given an $r$-message CSG with phase, the weak OSP protocol is constructed as in \cref{fig:weak-osp}. Our protocol follows the construction of OSP from a CSG in~\cite{C:BarKhu25} with several modifications.

\begin{figure}[H]
\centering
\fbox{\begin{minipage}{\dimexpr\textwidth-2\fboxsep-2\fboxrule\relax}
\begin{enumerate}\setlength{\itemsep}{0pt}\setlength{\abovedisplayskip}{5pt}\setlength{\belowdisplayskip}{5pt}
 \item The sender $\mathcal{S}$ and the receiver $\mathcal{R}$ run the CSG. $\mathcal{S}$ obtains $(\sigma_0,\sigma_1,\theta)$. $\mathcal{R}$ obtains registers $\mathbf{A}$ and $\mathbf{X}$, whose state is, up to a negligible error,
 \begin{align}
 |\psi\rangle=\frac{|0\rangle_{\mathbf{A}}|\sigma_0\rangle_{\mathbf{X}}+e^{i\theta}|1\rangle_{\mathbf{A}}|\sigma_1\rangle_{\mathbf{X}}}{\sqrt2}.
 \label{eq:weak-osp-state}
 \end{align}
 \item $\mathcal{S}$ samples strings $r_0,r_1\leftarrow\{0,1\}^n$, computes
 \begin{align}
 c\coloneqq b\oplus (r_0\cdot \sigma_0)\oplus (r_1\cdot \sigma_1) ,
 \label{eq:mask}
 \end{align}
 where $\cdot$ denotes the inner product of bit strings modulo $2$, and sends $(r_0,r_1,c)$ to $\mathcal{R}$.
 \item $\mathcal{R}$ applies the unitary $|\beta\rangle_{\mathbf{A}}|x\rangle_{\mathbf{X}}|0\rangle_{\mathbf{O}}\mapsto|\beta\rangle_{\mathbf{A}}|x\rangle_{\mathbf{X}}|\beta c\oplus (r_\beta\cdot x)\rangle_{\mathbf{O}}$ to $\mathbf{A}$, $\mathbf{X}$, and a fresh qubit $\mathbf{O}$, which we call the \emph{output qubit}. It measures $\mathbf{X}$ in the Hadamard basis and obtains $\gamma\in\{0,1\}^n$. It samples $\zeta\leftarrow\{0,1\}$, applies the phase gate $|0\rangle\langle0|+i|1\rangle\langle1|$ to $\mathbf{A}$ if $\zeta=1$, measures $\mathbf{A}$ in the Hadamard basis, and obtains $D\in\{0,1\}$.
 \item $\mathcal{R}$ sends $(\gamma,\zeta,D)$ to $\mathcal{S}$ and keeps $\mathbf{O}$.
 \item $\mathcal{S}$ computes $\omega\coloneqq\theta+\pi\zeta/2+\pi\,\gamma\cdot(\sigma_0\oplus \sigma_1)$ and outputs
 \begin{align}
 s\coloneqq
 \begin{cases}
 r_0\cdot\sigma_0 & \text{if } b=0,\\
 D\oplus\mathbf{1}\{\cos\omega<0\} & \text{if } b=1 .
 \end{cases}
 \label{eq:senderbit}
 \end{align}
 Since $\omega$ is a rational multiple of $\pi$, $\mathcal{S}$ can decide whether $\cos\omega<0$ exactly.
\end{enumerate}
\end{minipage}}
\caption{The weak OSP protocol from a CSG with phase.}
\label{fig:weak-osp}
\end{figure}

\paragraph{Weak correctness.}
We first assume that the receiver's state after step 1 of \cref{fig:weak-osp} is exactly $|\psi\rangle$ in \cref{eq:weak-osp-state}. Write $\delta\coloneqq r_0\cdot\sigma_0$. By \cref{eq:mask}, $c\oplus (r_1\cdot \sigma_1)=\delta\oplus b$, so the unitary in step 3 maps $|\psi\rangle|0\rangle_{\mathbf{O}}$ to
\begin{align}
 \frac{|0\rangle_{\mathbf{A}}|\sigma_0\rangle_{\mathbf{X}}|\delta\rangle_{\mathbf{O}}+e^{i\theta}|1\rangle_{\mathbf{A}}|\sigma_1\rangle_{\mathbf{X}}|\delta\oplus b\rangle_{\mathbf{O}}}{\sqrt2} .
\end{align}
Measuring $\mathbf{X}$ in the Hadamard basis with outcome $\gamma$ multiplies the two terms by $(-1)^{\gamma\cdot \sigma_0}$ and $(-1)^{\gamma\cdot \sigma_1}$, and the phase gate multiplies the second term by $e^{i\pi\zeta/2}$. Hence, for every outcome $\gamma$, just before $\mathbf{A}$ is measured, registers $\mathbf{A}$ and $\mathbf{O}$ are in the state
\begin{align}
 \frac{|0\rangle_{\mathbf{A}}|\delta\rangle_{\mathbf{O}}+e^{i\omega}|1\rangle_{\mathbf{A}}|\delta\oplus b\rangle_{\mathbf{O}}}{\sqrt2}
 \label{eq:osp-phase}
\end{align}
up to a global phase, with $\omega$ as in step 5 of \cref{fig:weak-osp}. If $b=0$, then $\mathbf{O}$ is in the state $|\delta\rangle=|s\rangle$. Suppose $b=1$. If measuring $\mathbf{A}$ in the Hadamard basis gives the outcome $D$, register $\mathbf{O}$ is left in the state
\begin{align}
 \frac{|\delta\rangle+(-1)^De^{i\omega}|\delta\oplus1\rangle}{\sqrt2} .
 \label{eq:osp-qubit}
\end{align}
Let $\rho$ be the state in \cref{eq:osp-qubit}. We show that $\langle s|H\rho H|s\rangle\geq3/4$ on average over $\zeta$. A direct calculation gives $\langle D|H\rho H|D\rangle=(1+\cos\omega)/2$ and $\langle D\oplus1|H\rho H|D\oplus1\rangle=(1-\cos\omega)/2$, independently of $\delta$. If $\cos\omega\geq0$, then $s=D$ by \cref{eq:senderbit}, and hence $\langle s|H\rho H|s\rangle=(1+\cos\omega)/2=(1+|\cos\omega|)/2$. If $\cos\omega<0$, then $s=D\oplus1$, and hence $\langle s|H\rho H|s\rangle=(1-\cos\omega)/2=(1+|\cos\omega|)/2$. Write $\omega_0\coloneqq\theta+\pi\,\gamma\cdot(\sigma_0\oplus \sigma_1)$, so that $\omega=\omega_0+\pi\zeta/2$. Then $\langle s|H\rho H|s\rangle$ is $(1+|\cos\omega_0|)/2$ for $\zeta=0$, and $(1+|\sin\omega_0|)/2$ for $\zeta=1$. Since $\zeta$ is uniform and independent of $\gamma$, averaging over $\zeta$ gives
\begin{align}
 \frac12+\frac{|\cos\omega_0|+|\sin\omega_0|}{4}\ \geq\ \frac34 ,
 \label{eq:osp-bias}
\end{align}
where the inequality holds because $|\cos\omega_0|+|\sin\omega_0|\geq\cos^2\omega_0+\sin^2\omega_0=1$.

The left-hand side of \cref{eq:weak-correctness} is the probability that measuring $\mathbf{O}$ in the basis $\{H^b|0\rangle,H^b|1\rangle\}$ gives $s$. We have shown that it is $1$ for $b=0$ and at least $3/4$ for $b=1$ when the state after step 1 is $|\psi\rangle$. By \cref{eq:csg-correctness}, the actual state has expected fidelity at least $1-\mathsf{negl}(\lambda)$ with $|\psi\rangle$, so its expected trace distance from $|\psi\rangle$ is negligible, and the probability changes by a negligible amount. This proves \cref{eq:weak-correctness}.

\paragraph{Basis hiding.}
We use the following form of the quantum Goldreich--Levin theorem.

\begin{lemma}[Quantum Goldreich--Levin {\cite{STACS:AdcCle02,C:BarKhu25}}]\label{lem:gl}
Let $x\in\{0,1\}^\nu$ and let
\begin{align}
 W\coloneqq\sum_{r\in\{0,1\}^\nu}|r\rangle\langle r|_{\mathbf{R}}\otimes W_r ,
 \label{eq:gl-controlled}
\end{align}
where each $W_r$ is a unitary that acts on a work register initialized to $|\xi\rangle$ and a qubit $\mathbf{T}$ initialized to $|0\rangle$. Let
\begin{align}
 p\coloneqq\frac{1}{2^\nu}\sum_{r\in\{0,1\}^\nu}\bigl\|\langle r\cdot x|_{\mathbf{T}}\,W_r|\xi\rangle|0\rangle_{\mathbf{T}}\bigr\|^2 .
 \label{eq:gl-p}
\end{align}
The following algorithm outputs $x$ with probability at least $(2p-1)^2$. Prepare $\mathbf{R}$ in $|+\rangle^{\otimes\nu}$, apply $W$, then $Z$ to $\mathbf{T}$, and then $W^\dagger$. Apply $H^{\otimes\nu}$ to $\mathbf{R}$, measure $\mathbf{R}$ in the standard basis, and output the measurement outcome.
\end{lemma}

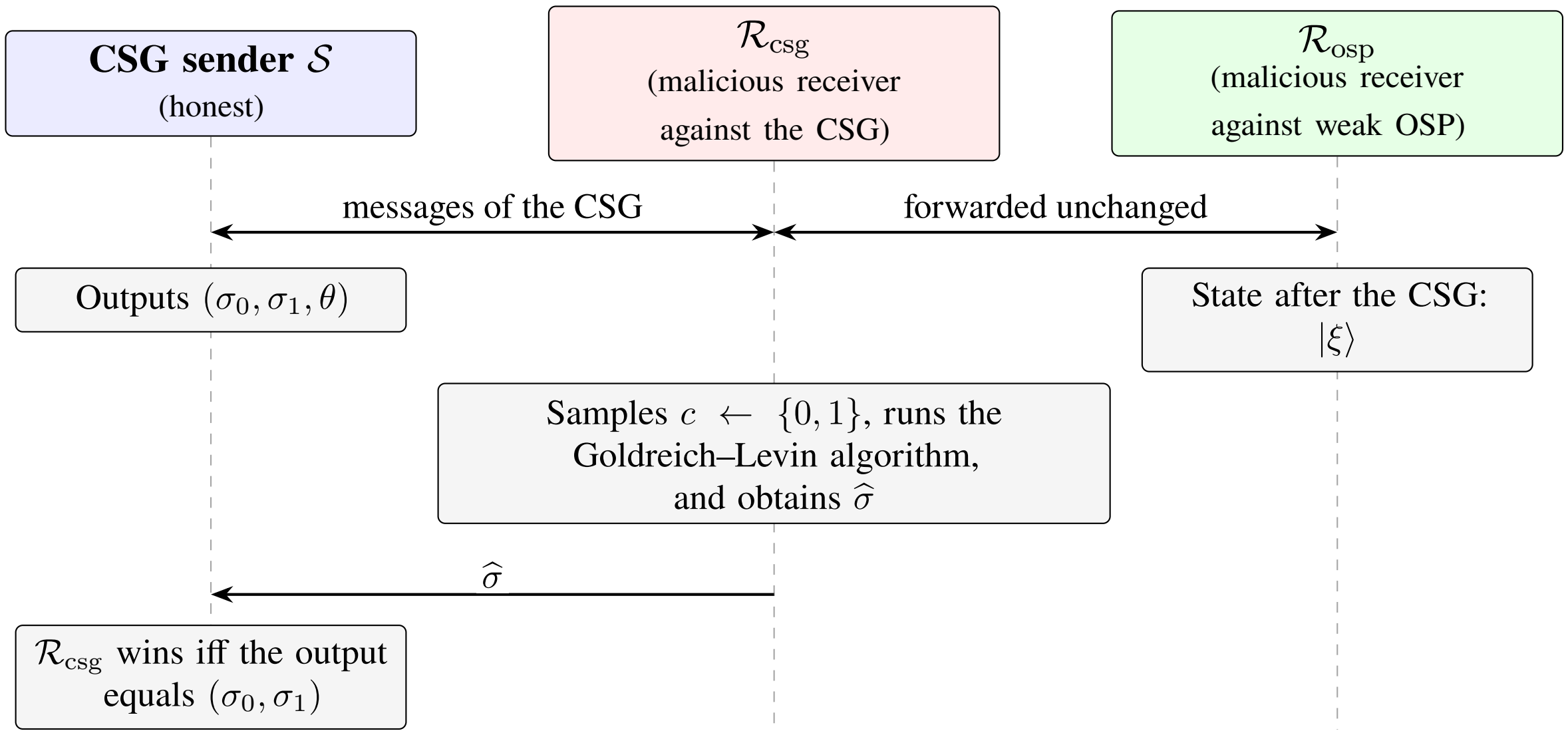
\begin{figure}[H]
 \centering
 \input{fig_osp_reduction}
 \caption{The reduction in the proof of basis hiding in \cref{thm:csg-to-osp}.}
 \label{fig:osp-reduction}
\end{figure}

Let $\mathcal{R}_{\mathrm{osp}}$ be a malicious receiver of the weak OSP protocol, and let
\begin{align}
 \varepsilon\coloneqq\bigl|\Pr[\mathcal{R}_{\mathrm{osp}}\text{ outputs }1\mid b=0]-\Pr[\mathcal{R}_{\mathrm{osp}}\text{ outputs }1\mid b=1]\bigr|
 \label{eq:osp-advantage}
\end{align}
be its advantage in the basis-hiding experiment. We construct a receiver $\mathcal{R}_{\mathrm{csg}}$ for the CSG such that $\mathcal{R}_{\mathrm{csg}}$ outputs $(\sigma_0,\sigma_1)$ with probability at least $\varepsilon^2$. By search security, $\varepsilon$ is negligible.
The receiver $\mathcal{R}_{\mathrm{csg}}$ works as follows (see \cref{fig:osp-reduction}).
\begin{enumerate}
 \item $\mathcal{R}_{\mathrm{csg}}$ forwards the messages of the CSG between the honest sender $\mathcal{S}$ of the CSG and $\mathcal{R}_{\mathrm{osp}}$. At the end, $\mathcal{S}$ holds $(\sigma_0,\sigma_1,\theta)$. Write $\sigma\coloneqq(\sigma_0,\sigma_1)$, and write $|\xi\rangle$ for the state of $\mathcal{R}_{\mathrm{osp}}$ at this point, including any fresh work qubits needed below.
 \item $\mathcal{R}_{\mathrm{csg}}$ samples $c\leftarrow\{0,1\}$. It runs the algorithm of \cref{lem:gl} with $\nu\coloneqq2n$, $r\coloneqq(r_0,r_1)$, and $x\coloneqq\sigma$, and outputs the output $\widehat{\sigma}$ of the algorithm. Here, $W_r$ is defined as follows. It first applies the operation that $\mathcal{R}_{\mathrm{osp}}$ performs after receiving the message $(r_0,r_1,c)$, where every measurement is replaced by CNOT gates onto fresh qubits. It then XORs $\hat b\oplus c$ into $\mathbf{T}$, where $\hat b$ is the output bit of $\mathcal{R}_{\mathrm{osp}}$: it applies a CNOT gate from the qubit that holds $\hat b$ to $\mathbf{T}$, and the Pauli $X$ gate to $\mathbf{T}$ if $c=1$.
\end{enumerate}

Fix an execution of the CSG and the bit $c$ sampled by $\mathcal{R}_{\mathrm{csg}}$, which fixes $\sigma$, $\theta$, and $|\xi\rangle$. Let $p$ be as defined in \cref{eq:gl-p}. By \cref{lem:gl}, $\mathcal{R}_{\mathrm{csg}}$ outputs $\sigma$ with probability at least $(2p-1)^2$.

We relate $p$ to the basis-hiding experiment. By \cref{eq:gl-p} and the definition of $W_r$,
\begin{align}
 p=\Pr_{r}\bigl[\hat b\oplus c=r\cdot\sigma\bigr] ,
 \label{eq:osp-p}
\end{align}
where $r=(r_0,r_1)$ is uniform, and $\hat b$ is the output bit of $\mathcal{R}_{\mathrm{osp}}$ on the message $(r_0,r_1,c)$.
In the basis-hiding experiment with input $b$, after the CSG, $\mathcal{S}$ samples a uniform $r$ and sends $(r_0,r_1,c)$ with $c=b\oplus r\cdot\sigma$ by \cref{eq:mask}, and $\mathcal{R}_{\mathrm{osp}}$ outputs $\hat b$. For the fixed execution of the CSG,
\begin{align}
 \mathbb{E}_c[2p-1]
 &=\sum_{c\in\{0,1\}}\Pr_{r}\bigl[\hat b\oplus c=r\cdot\sigma\bigr]-1
 =\Pr[\hat b=0\mid b=0]+\Pr[\hat b=1\mid b=1]-1 \nonumber\\
 &=\Pr[\hat b=1\mid b=1]-\Pr[\hat b=1\mid b=0] ,
 \label{eq:osp-correlation}
\end{align}
where the expectation is over a uniform $c$, and the first equality follows from \cref{eq:osp-p}. The second equality holds for the following reason. Fix $r$, and recall that $\sigma$ is also fixed. If $c=r\cdot\sigma$, then $(r_0,r_1,c)$ is the message that $\mathcal{S}$ sends for $b=0$, and $\hat b\oplus c=r\cdot\sigma$ if and only if $\hat b=0$. If $c=r\cdot\sigma\oplus1$, then $(r_0,r_1,c)$ is the message that $\mathcal{S}$ sends for $b=1$, and $\hat b\oplus c=r\cdot\sigma$ if and only if $\hat b=1$.
Since the execution of the CSG does not depend on $b$, taking the expectation of \cref{eq:osp-correlation} over that execution gives $|\mathbb{E}[2p-1]|=\varepsilon$ by \cref{eq:osp-advantage}, where the expectation is over the execution of the CSG and $c$. Therefore,
\begin{align}
 \Pr[\widehat{\sigma}=\sigma]\geq\mathbb{E}[(2p-1)^2]\geq(\mathbb{E}[2p-1])^2=\varepsilon^2 ,
 \label{eq:osp-extraction}
\end{align}
where the first inequality follows from \cref{lem:gl} and the second from Jensen's inequality.
This proves \cref{thm:csg-to-osp}.

\subsection{The Claw-State Generator from Abelian OWGAs}\label{sec:csg-protocol}

Let $(\mathbb{G},\mathbb{S},\star)$ be an abelian OWGA. Throughout the rest of this section, we write the abelian group $\mathbb{G}$ additively. Group elements have a fixed-length encoding of $\ell$ bits. Let
\begin{align}
 d\coloneqq\ell+4\lambda,\qquad L\coloneqq 2^{2\lambda},\qquad
 m\coloneqq 32\lambda .
 \label{eq:osp-parameters}
\end{align}
For $g_1,\ldots,g_d\in \mathbb{G}$ and $v\in\mathbb{Z}^d$, put $\phi(v)\coloneqq\sum_{j=1}^d v_jg_j$. The construction of the CSG is given in \cref{fig:csg}.

\paragraph{Correctness.}
We first assume that the sampling and the Fourier transform $F$ are exact, and show that the expected fidelity in \cref{eq:csg-correctness} is at least $1-d/L$. The errors of approximate sampling and of the implementation of $F$ are negligible. Fix the sender's coins.

\paragraph{The state before the Fourier transform.}
Register $\mathbf{C}$ is not used after it is measured in step 2. Hence we can postpone this measurement to the end of the protocol, and assume that $V$ and $\sigma_0$, which depend on $z$, are computed coherently, controlled by $\mathbf{C}$. By \cref{eq:prepare}, the content of $\mathbf{C}$ is $z=\phi(v)\star x$ in the terms with $|0\rangle_{\mathbf{A}}$, and $z=\phi(v)\star y$ in the terms with $|1\rangle_{\mathbf{A}}$. If $z=\phi(v)\star x$, then by the definition of $U$,
\begin{align}
 (\phi(v)\star U_j)_{j=1}^m=(\phi(v)\star(u_j\star x))_{j=1}^m=(u_j\star(\phi(v)\star x))_{j=1}^m=(u_j\star z)_{j=1}^m=\sigma_0 ,
 \label{eq:osp-label0}
\end{align}
where the second equality holds since $\mathbb{G}$ is abelian. If $z=\phi(v)\star y$, then similarly, by the definition of $V$,
\begin{align}
 ((-\phi(v))\star V_j)_{j=1}^m=((-\phi(v))\star(t_j\star(\phi(v)\star y)))_{j=1}^m=(t_j\star y)_{j=1}^m=\sigma_1 .
 \label{eq:osp-label1}
\end{align}
Therefore, by \cref{eq:osp-eval}, the state after the unitary of step 4 is
\begin{align}
 |\Psi\rangle\coloneqq\frac{1}{\sqrt{2L^d}}\sum_{v\in\mathbb{Z}_L^d}
 \Bigl(|0\rangle_{\mathbf{A}}|v\rangle_{\mathbf{B}}|\phi(v)\star x\rangle_{\mathbf{C}}|\sigma_0\rangle_{\mathbf{X}}
 +|1\rangle_{\mathbf{A}}|v\rangle_{\mathbf{B}}|\phi(v)\star y\rangle_{\mathbf{C}}|\sigma_1\rangle_{\mathbf{X}}\Bigr),
 \label{eq:osp-state-v}
\end{align}
where, in each term, $\sigma_0=(u_j\star z)_{j=1}^m$ for the content $z$ of $\mathbf{C}$. In the terms with $|1\rangle_{\mathbf{A}}$, we change the summation variable from $v$ to $w\coloneqq v+\alpha$ in $\mathbb{Z}_L^d$. In the terms with $|0\rangle_{\mathbf{A}}$, we write $w$ for $v$. Then
\begin{align}
 |\Psi\rangle=\frac{1}{\sqrt{2L^d}}\sum_{w\in\mathbb{Z}_L^d}
 \Bigl(|0\rangle_{\mathbf{A}}|w\rangle_{\mathbf{B}}|\phi(w)\star x\rangle_{\mathbf{C}}|\sigma_0\rangle_{\mathbf{X}}
 +|1\rangle_{\mathbf{A}}|w-\alpha\rangle_{\mathbf{B}}|\phi(w-\alpha)\star y\rangle_{\mathbf{C}}|\sigma_1\rangle_{\mathbf{X}}\Bigr).
 \label{eq:osp-after-step4}
\end{align}

\begin{figure}[H]
\centering
\fbox{\begin{minipage}{\dimexpr\textwidth-2\fboxsep-2\fboxrule\relax}
\begin{enumerate}
 \item $\mathcal{S}$ samples $x\leftarrow \mathbb{S}$, $g_1,\ldots,g_d\leftarrow \mathbb{G}$, and $\alpha\leftarrow\{0,1\}^d$. It sets $a\coloneqq\phi(\alpha)$ and $y\coloneqq a\star x$, and sends $(x,y,g_1,\ldots,g_d)$.
 \item $\mathcal{R}$ prepares
 \begin{align}
 \frac{1}{\sqrt{2L^d}}\sum_{v\in\mathbb{Z}_L^d}
 \bigl(|0\rangle_{\mathbf{A}}|v\rangle_{\mathbf{B}}|\phi(v)\star x\rangle_{\mathbf{C}}
 +|1\rangle_{\mathbf{A}}|v\rangle_{\mathbf{B}}|\phi(v)\star y\rangle_{\mathbf{C}}\bigr) ,
 \label{eq:prepare}
 \end{align}
 where, for $v\in\mathbb{Z}_L^d$, we regard each coordinate $v_j$ as an integer in $\{0,\ldots,L-1\}$ and compute $\phi(v)=\sum_jv_jg_j$ in $\mathbb{G}$ by the double-and-add method, which takes $O(d\lambda)$ group operations. $\mathcal{R}$ measures register $\mathbf{C}$ in the standard basis, obtains a bit string $z$, and sends $z$ to $\mathcal{S}$. It keeps registers $\mathbf{A}$ and $\mathbf{B}$. If $z\notin \mathbb{S}$, $\mathcal{S}$ replaces $z$ by $x$.
 \item $\mathcal{S}$ samples $u_1,\ldots,u_m,t_1,\ldots,t_m\leftarrow \mathbb{G}$ and defines $U,V\in \mathbb{S}^m$ and two \emph{labels} $\sigma_0,\sigma_1\in \mathbb{S}^m$ by
 \begin{align}
 U&\coloneqq(u_j\star x)_{j=1}^m, & \sigma_0&\coloneqq(u_j\star z)_{j=1}^m,\\
 V&\coloneqq(t_j\star z)_{j=1}^m, & \sigma_1&\coloneqq(t_j\star y)_{j=1}^m .
 \label{eq:strings}
 \end{align}
 It sends $(U,V)$ to $\mathcal{R}$.
 \item $\mathcal{R}$ applies the unitary
 \begin{align}
 |0\rangle_{\mathbf{A}}|v\rangle_{\mathbf{B}}|0\rangle_{\mathbf{X}}&\mapsto|0\rangle_{\mathbf{A}}|v\rangle_{\mathbf{B}}|(\phi(v)\star U_j)_{j=1}^m\rangle_{\mathbf{X}} , \notag\\
 |1\rangle_{\mathbf{A}}|v\rangle_{\mathbf{B}}|0\rangle_{\mathbf{X}}&\mapsto|1\rangle_{\mathbf{A}}|v\rangle_{\mathbf{B}}|((-\phi(v))\star V_j)_{j=1}^m\rangle_{\mathbf{X}}
 \label{eq:osp-eval}
 \end{align}
 to registers $\mathbf{A}$, $\mathbf{B}$, and a fresh register $\mathbf{X}$. It then applies the Fourier transform
 \begin{align}
 F|v\rangle=L^{-d/2}\sum_{k\in\mathbb{Z}_L^d}
 e^{2\pi i\langle k,v\rangle/L}|k\rangle
 \label{eq:osp-fourier}
 \end{align}
 to register $\mathbf{B}$, measures it in the standard basis, and obtains $k\in\mathbb{Z}_L^d$. It sends $k$ to $\mathcal{S}$ and outputs registers $\mathbf{A}$ and $\mathbf{X}$.
\end{enumerate}
The sender outputs $(\sigma_0,\sigma_1,\theta)$ with $\theta\coloneqq-2\pi\langle k,\alpha\rangle/L\bmod2\pi$, where $\langle k,\alpha\rangle$ is computed in $\mathbb{Z}$.
\end{minipage}}
\caption{The CSG with phase from an abelian OWGA.}
\label{fig:csg}
\end{figure}

\paragraph{The ideal state.}
Let $|\Psi'\rangle$ be the state obtained from \cref{eq:osp-after-step4} by replacing the content $\phi(w-\alpha)\star y$ of $\mathbf{C}$ in the second term with $\phi(w)\star x$, i.e.,
\begin{align}
 |\Psi'\rangle\coloneqq\frac{1}{\sqrt{2L^d}}\sum_{w\in\mathbb{Z}_L^d}
 |\phi(w)\star x\rangle_{\mathbf{C}}\otimes
 \Bigl(|0\rangle_{\mathbf{A}}|w\rangle_{\mathbf{B}}|\sigma_0\rangle_{\mathbf{X}}
 +|1\rangle_{\mathbf{A}}|w-\alpha\rangle_{\mathbf{B}}|\sigma_1\rangle_{\mathbf{X}}\Bigr).
 \label{eq:osp-ideal}
\end{align}
We show the following two facts.
\begin{enumerate}
 \item If the state before the Fourier transform is $|\Psi'\rangle$ instead of $|\Psi\rangle$, then $\mathcal{R}$ outputs exactly the state $|\psi\rangle$ in \cref{eq:csg-correctness}.
 \item $\langle\Psi'|\Psi\rangle\geq1-d/(2L)$.
\end{enumerate}

\paragraph{Proof of the first fact.}
By \cref{eq:osp-fourier}, $F|w-\alpha\rangle=L^{-d/2}\sum_{k}e^{2\pi i\langle k,w\rangle/L}e^{-2\pi i\langle k,\alpha\rangle/L}|k\rangle$. Hence applying $F$ to register $\mathbf{B}$ of $|\Psi'\rangle$ gives
\begin{align}
 \frac{1}{\sqrt{2}L^d}\sum_{w,k\in\mathbb{Z}_L^d}e^{2\pi i\langle k,w\rangle/L}
 |\phi(w)\star x\rangle_{\mathbf{C}}|k\rangle_{\mathbf{B}}\otimes
 \Bigl(|0\rangle_{\mathbf{A}}|\sigma_0\rangle_{\mathbf{X}}
 +e^{-2\pi i\langle k,\alpha\rangle/L}|1\rangle_{\mathbf{A}}|\sigma_1\rangle_{\mathbf{X}}\Bigr).
 \label{eq:osp-ideal-fourier}
\end{align}
If the measurements of $\mathbf{C}$ and $\mathbf{B}$ give $z$ and $k$, then the state of $\mathbf{A}$ and $\mathbf{X}$ is $(|0\rangle_{\mathbf{A}}|\sigma_0\rangle_{\mathbf{X}}+e^{i\theta}|1\rangle_{\mathbf{A}}|\sigma_1\rangle_{\mathbf{X}})/\sqrt2$ with $\sigma_0=(u_j\star z)_{j=1}^m$ and $\theta=-2\pi\langle k,\alpha\rangle/L\bmod2\pi$.

\paragraph{Proof of the second fact.}
In \cref{eq:osp-after-step4,eq:osp-ideal}, terms with different contents of $\mathbf{A}$ or $\mathbf{B}$ are orthogonal. The first terms are the same in both states. For each $w$, the second terms are the same if $\phi(w-\alpha)\star y=\phi(w)\star x$, and orthogonal otherwise. Hence
\begin{align}
 \langle\Psi'|\Psi\rangle=\frac12+\frac{1}{2L^d}\bigl|\{w\in\mathbb{Z}_L^d:\phi(w-\alpha)\star y=\phi(w)\star x\}\bigr| .
 \label{eq:osp-overlap}
\end{align}
Let $w\in\mathbb{Z}_L^d$ be such that $w_j\neq0$ for every $j$. There are $(L-1)^d$ such $w$, and we show that $\phi(w-\alpha)\star y=\phi(w)\star x$ for each of them. Recall that $\phi$ regards each coordinate as an integer in $\{0,\ldots,L-1\}$. Since $1\leq w_j\leq L-1$ and $\alpha_j\in\{0,1\}$, the integer $w_j-\alpha_j$ is in $\{0,\ldots,L-1\}$, and hence it is the $j$-th coordinate of $w-\alpha$. Therefore
\begin{align}
 \phi(w-\alpha)=\sum_{j=1}^d(w_j-\alpha_j)g_j=\phi(w)-\phi(\alpha)=\phi(w)-a ,
\end{align}
and, since $y=a\star x$,
\begin{align}
 \phi(w-\alpha)\star y=(\phi(w)-a)\star(a\star x)=\phi(w)\star x .
\end{align}
Hence, by \cref{eq:osp-overlap},
\begin{align}
 \langle\Psi'|\Psi\rangle\geq\frac12+\frac{(L-1)^d}{2L^d}\geq\frac12+\frac12\Bigl(1-\frac{d}{L}\Bigr)=1-\frac{d}{2L} ,
\end{align}
where the second inequality follows from Bernoulli's inequality $(1-1/L)^d\geq1-d/L$.

\paragraph{The fidelity.}
The operations after this point are the same for $|\Psi\rangle$ and $|\Psi'\rangle$. Hence, by the two facts, the fidelity in \cref{eq:csg-correctness} averaged over $z$ and $k$ is at least $|\langle\Psi'|\Psi\rangle|^2\geq(1-d/(2L))^2\geq1-d/L$ for every choice of the sender's coins. This proves \cref{eq:csg-correctness}, since $d$ is polynomial in $\lambda$ and $L=2^{2\lambda}$.

\subsection{Search Security: Rewinding the Receiver}\label{sec:osp-batch}

In this subsection and the next, we prove the search security of the CSG of \cref{fig:csg}. The proof has two steps. In this subsection, we show that a malicious receiver $\mathcal{R}^*$ that outputs $(\sigma_0,\sigma_1)$ with probability $\varepsilon$ gives an algorithm $\mathcal{B}$ that, given $x$, $y=a\star x$, and $m$ points $K_1,\ldots,K_m$ of the orbit $\mathbb{G}\star x$, outputs $a\star K_1,\ldots,a\star K_m$ with probability polynomial in $\varepsilon$ (\cref{lem:batch}). In \cref{sec:osp-inversion}, we construct from such an algorithm $\mathcal{B}$ an algorithm $\mathcal{A}$ that, given $x$ and $y=a\star x$, finds $a'$ with $a'\star x=y$ (\cref{lem:inv}). That is, $\mathcal{A}$ breaks the one-wayness of the group action, and therefore $\varepsilon$ is negligible.

\begin{lemma}\label{lem:batch}
Let $\mathcal{R}^*$ be a malicious QPT receiver for the CSG of \cref{fig:csg} that outputs $(\sigma_0,\sigma_1)$ with probability $\varepsilon$. Then there is a QPT algorithm $\mathcal{B}$ such that
\begin{align}
 \Pr\bigl[\mathcal{B}(x,a\star x,K)=(a\star K_j)_{j=1}^m\bigr]\geq(\varepsilon-2^{-2\lambda})^3
 \label{eq:batch}
\end{align}
for $x\leftarrow \mathbb{S}$, $a\leftarrow \mathbb{G}$, and $K=(K_1,\ldots,K_m)\leftarrow(\mathbb{G}\star x)^m$.
\end{lemma}

In the rest of this subsection, we prove \cref{lem:batch}. Let $\mathcal{R}^*$ and $\varepsilon$ be as in \cref{lem:batch}.

\paragraph{Idea.}
Write $K_j=u_j\star x$, where $u_j\in\mathbb{G}$ is unknown to $\mathcal{B}$. The algorithm $\mathcal{B}$ runs $\mathcal{R}^*$ twice from the same state after step 2 of \cref{fig:csg}.
\begin{enumerate}
 \item In the first run, $\mathcal{B}$ sends $K$ in place of $U$. If $\mathcal{R}^*$ succeeds, $\mathcal{B}$ obtains $\sigma_0=(u_j\star z)_{j=1}^m$.
 \item In the second run, $\mathcal{B}$ samples $q_1,\ldots,q_m\leftarrow\mathbb{G}$ and sends $(q_j\star(\sigma_0)_j)_{j=1}^m=((q_j+u_j)\star z)_{j=1}^m$ in place of $V$. If $\mathcal{R}^*$ succeeds, $\mathcal{B}$ obtains $\sigma_1=((q_j+u_j)\star y)_{j=1}^m$. Applying $-q_j$ to its $j$-th entry gives $u_j\star y=a\star K_j$.
\end{enumerate}
The following lemma of Unruh~\cite{EC:Unruh12} shows that both runs succeed with probability at least the cube of the probability that a single run succeeds.

\begin{lemma}[Rewinding lemma {\cite{EC:Unruh12}}]\label{lem:rewind}
Let $(P_i)_{i\in\mathcal{I}}$ be a finite family of projectors and let $|\xi\rangle$ be a state. Then
\begin{align}
 \mathbb{E}_{i,i'}\|P_{i'}P_i|\xi\rangle\|^2\geq\bigl(\mathbb{E}_{i}\|P_i|\xi\rangle\|^2\bigr)^3,
 \label{eq:unruh}
\end{align}
where $i$ and $i'$ are independent and uniform over $\mathcal{I}$.
\end{lemma}

\paragraph{The algorithm $\mathcal{B}$.}
The algorithm $\mathcal{B}$ is given in \cref{fig:dh}. It uses the following unitary $E_C$. In \cref{fig:csg}, the only message that $\mathcal{R}^*$ receives after step 2 is the message $C=(U,V)$ of step 3, and the message $k$ of step 4 is sent by $\mathcal{R}^*$ itself. Hence the computation of $\mathcal{R}^*$ after step 2 is a unitary $E_C$ on its state, followed by a measurement of an output register that yields its output.

\begin{figure}[H]
\centering
\fbox{\begin{minipage}{\dimexpr\textwidth-2\fboxsep-2\fboxrule\relax}
Input: $(x,y,K)$ with $x\in \mathbb{S}$, $y\in \mathbb{G}\star x$, and $K\in(\mathbb{G}\star x)^m$.
\begin{enumerate}
 \item Sample $g_1,\ldots,g_d\leftarrow \mathbb{G}$ and run $\mathcal{R}^*$ through step 2 of \cref{fig:csg} on the message $(x,y,g_1,\ldots,g_d)$. Let $z$ be the message of $\mathcal{R}^*$. If $z\notin \mathbb{S}$, replace $z$ by $x$.
 \item Sample $t_1,\ldots,t_m\leftarrow \mathbb{G}$ and set $V\coloneqq(t_j\star z)_{j=1}^m$ and $C\coloneqq(K,V)$. Apply $E_C$ to the state of $\mathcal{R}^*$, measure the output register, and let $\widetilde{\sigma}_0$ be the first label of the outcome. Then apply $E_C^\dagger$.
 \item Sample $u'_1,\ldots,u'_m,q_1,\ldots,q_m\leftarrow \mathbb{G}$ and set $U'\coloneqq(u'_j\star x)_{j=1}^m$, $V'\coloneqq(q_j\star(\widetilde{\sigma}_0)_j)_{j=1}^m$, and $C'\coloneqq(U',V')$. Apply $E_{C'}$ to the state of $\mathcal{R}^*$, measure the output register, and let $\widetilde{\sigma}'_1$ be the second label of the outcome. Output $((-q_j)\star(\widetilde{\sigma}'_1)_j)_{j=1}^m$.
\end{enumerate}
The algorithm aborts if some $(\widetilde{\sigma}_0)_j$ or $(\widetilde{\sigma}'_1)_j$ is not in $\mathbb{S}$.
\end{minipage}}
\caption{The algorithm $\mathcal{B}$ of \cref{lem:batch}.}
\label{fig:dh}
\end{figure}

\begin{proof}[Proof of \cref{lem:batch}]
We show that the algorithm $\mathcal{B}$ of \cref{fig:dh} satisfies \cref{eq:batch}.

\emph{Notation.} The input of $\mathcal{B}$ is $(x,y,K)$ with $y=a\star x$. By \cref{lem:os}, we may assume that $K=(u_j\star x)_{j=1}^m$ for $u\leftarrow \mathbb{G}^m$, where $u$ is not given to $\mathcal{B}$. Consider an execution of step 1 of \cref{fig:dh}, which fixes $z$. Recall that, in step 3 of \cref{fig:csg}, $\mathcal{S}$ samples $u,t\in\mathbb{G}^m$ and defines $(U,V)$ and $(\sigma_0,\sigma_1)$ from them. We call these the message and the labels for $(u,t)$.

\emph{The output of $\mathcal{B}$.} In \cref{fig:dh}, step 2 is the first run of $\mathcal{R}^*$ and step 3 is the second run. We state precisely when each run succeeds, and show that $\mathcal{B}$ outputs $(a\star K_j)_{j=1}^m$ if both runs succeed.
\begin{itemize}
 \item \emph{First run (step 2).} Let $t\coloneqq(t_j)_{j=1}^m$ be the vector sampled in step 2. Then $C=(K,V)$ is the message for $(u,t)$. The first run succeeds if the measurement of step 2 gives the labels for $(u,t)$. In this case, $(\widetilde{\sigma}_0)_j=u_j\star z$ for every $j$.
 \item \emph{Second run (step 3).} Suppose that the first run succeeds. Then $V'_j=q_j\star(u_j\star z)=(q_j+u_j)\star z$ for every $j$. Hence $C'=(U',V')$ is the message for $(u',t')$, where $u'\coloneqq(u'_j)_{j=1}^m$ and $t'\coloneqq(q_j+u_j)_{j=1}^m$. The second run succeeds if the measurement of step 3 gives the labels for $(u',t')$. In this case, $(\widetilde{\sigma}'_1)_j=t'_j\star y=(q_j+u_j)\star y$ for every $j$.
 \item \emph{Output.} If both runs succeed, the $j$-th entry of the output is $(-q_j)\star\bigl((q_j+u_j)\star y\bigr)=u_j\star y=(u_j+a)\star x=a\star K_j$.
\end{itemize}

\emph{Success probability.} Let $|\xi\rangle$ be the state of $\mathcal{R}^*$ after step 1 of \cref{fig:dh}. We may assume that $|\xi\rangle$ is pure for the following two reasons. First, $\mathcal{R}^*$ can defer its measurements other than the measurement that gives $z$. Second, if the advice of $\mathcal{R}^*$ is a mixed state, we replace it with a purification. Since $\mathcal{R}^*$ does not act on the purifying register, this does not change its behavior. For $u,t\in \mathbb{G}^m$, let $(U,V)$ and $(\sigma_0,\sigma_1)$ be the message and the labels for $(u,t)$, and let
\begin{align}
 P_{u,t}\coloneqq E_{(U,V)}^\dagger\bigl(|\sigma_0,\sigma_1\rangle\langle\sigma_0,\sigma_1|\otimes I\bigr)E_{(U,V)},
 \label{eq:projector}
\end{align}
where $|\sigma_0,\sigma_1\rangle\langle\sigma_0,\sigma_1|$ acts on the output register. Each $P_{u,t}$ is a projector. Let
\begin{align}
 p_\xi\coloneqq\mathbb{E}_{u,t}\|P_{u,t}|\xi\rangle\|^2,
 \label{eq:pxi}
\end{align}
where $(u,t)$ is uniform over $\mathbb{G}^m\times \mathbb{G}^m$. Then $p_\xi$ is the probability that $\mathcal{R}^*$ outputs $(\sigma_0,\sigma_1)$ in \cref{fig:csg} when the messages of steps 1 and 2 are $(x,y,g_1,\ldots,g_d)$ and $z$ and its state after step 2 is $|\xi\rangle$.

In \cref{fig:dh}, the pair $(u,t)$ is uniform over $\mathbb{G}^m\times \mathbb{G}^m$. If the first run succeeds, then the state after applying $E_C^\dagger$ in step 2 is $P_{u,t}|\xi\rangle/\|P_{u,t}|\xi\rangle\|$, and the pair $(u',t')$ is uniform over $\mathbb{G}^m\times \mathbb{G}^m$ and independent of $(u,t)$. Hence both runs succeed with probability
\begin{align}
 \mathbb{E}_{u,t}\,\mathbb{E}_{u',t'}\|P_{u',t'}P_{u,t}|\xi\rangle\|^2\geq p_\xi^3 ,
 \label{eq:rewind}
\end{align}
where the inequality follows from \cref{lem:rewind} applied to the family $(P_{u,t})_{(u,t)\in \mathbb{G}^m\times \mathbb{G}^m}$ and the state $|\xi\rangle$.

Finally, we average over step 1 of \cref{fig:dh}. By \cref{eq:rewind} and Jensen's inequality, $\mathcal{B}$ succeeds with probability at least $\mathbb{E}[p_\xi^3]\geq(\mathbb{E}[p_\xi])^3$. It remains to show that $\mathbb{E}[p_\xi]\geq\varepsilon-2^{-2\lambda}$.

\emph{Uniform $a$.} Step 1 of \cref{fig:dh} is steps 1 and 2 of \cref{fig:csg}, except that $a$ is uniform over $\mathbb{G}$ and independent of $g_1,\ldots,g_d$, whereas $\mathcal{S}$ sets $a\coloneqq\phi(\alpha)$. Hence $\mathbb{E}[p_\xi]$ is the probability that $\mathcal{R}^*$ outputs $(\sigma_0,\sigma_1)$ in the CSG of \cref{fig:csg} in which $\mathcal{S}$ samples $a\leftarrow\mathbb{G}$ in step 1. We compare it with $\varepsilon$. The messages of $\mathcal{S}$ and the labels depend on $\alpha$ only through $a$. By a special case of the leftover hash lemma~\cite{FOCS:ImpZuc89} for subset sums in a finite abelian group~\cite{JACM:Regev09}, the statistical distance between the distributions of $(g_1,\ldots,g_d,\phi(\alpha))$ for $\alpha\leftarrow\{0,1\}^d$ and of $(g_1,\ldots,g_d,a)$ for $a\leftarrow\mathbb{G}$ is at most $\frac12\sqrt{|\mathbb{G}|\,2^{-d}}\leq2^{-2\lambda}$, since $|\mathbb{G}|\leq2^\ell$ and $d=\ell+4\lambda$. Hence $\mathbb{E}[p_\xi]\geq\varepsilon-2^{-2\lambda}$, which proves \cref{eq:batch}.
\end{proof}

\subsection{Search Security: Inverting the Group Action}\label{sec:osp-inversion}

In this subsection, we prove the following lemma and complete the proof of \cref{thm:csg}.

\begin{lemma}\label{lem:inv}
Let $\eta=\eta(\lambda)$ be an inverse polynomial, and let $\mathcal{B}$ be a QPT algorithm such that
\begin{align}
 \Pr\bigl[\mathcal{B}(x,a\star x,K)=(a\star K_j)_{j=1}^m\bigr]\geq\eta(\lambda)
 \label{eq:dh-hyp}
\end{align}
for $x\leftarrow \mathbb{S}$, $a\leftarrow \mathbb{G}$, and $K=(K_1,\ldots,K_m)\leftarrow(\mathbb{G}\star x)^m$, for infinitely many $\lambda$. Then there is a QPT algorithm $\mathcal{A}$ such that
\begin{align}
 \Pr\bigl[a'\in \mathbb{G}\ \land\ a'\star x=a\star x\bigr]\geq\eta(\lambda)/2-\mathsf{negl}(\lambda)
 \label{eq:inv}
\end{align}
for $x\leftarrow \mathbb{S}$, $a\leftarrow \mathbb{G}$, and $a'\leftarrow\mathcal{A}(x,a\star x)$, for infinitely many $\lambda$.
\end{lemma}

\paragraph{Idea.}
The proof has two steps.
\begin{enumerate}
 \item From $\mathcal{B}$, we construct an algorithm $\mathcal{A}_{\mathrm{add}}$ that, given $a_1\star x$ and $a_2\star x$, outputs $(a_1+a_2)\star x$ except with negligible probability (\cref{clm:add}).
 \item Galbraith, Panny, Smith, and Vercauteren~\cite{EPRINT:GPSV18} constructed the following quantum algorithm (\cref{lem:gpsv}). Its input is $x\in\mathbb{S}$, $y\in\mathbb{G}\star x$, and elements $g_1,\ldots,g_d$ that generate $\mathbb{G}$. Its output is $a'\in\mathbb{G}$ such that $a'\star x=y$. The algorithm queries an oracle that, on input $a_1\star x$ and $a_2\star x$, returns $(a_1+a_2)\star x$. We use $\mathcal{A}_{\mathrm{add}}$ in place of the oracle. In our case, generators of $\mathbb{G}$ may not be known. We therefore sample $g_1,\ldots,g_d\leftarrow\mathbb{G}$, which generate $\mathbb{G}$ except with negligible probability~\cite{KitSheVya02}.
\end{enumerate}

\paragraph{Step 1: the algorithm $\mathcal{A}_{\mathrm{add}}$.}

\begin{claim}\label{clm:add}
There is a QPT algorithm $\mathcal{A}_{\mathrm{add}}$ that satisfies
\begin{align}
 \Pr_{x\leftarrow \mathbb{S}}\Bigl[\forall a_1,a_2\in \mathbb{G}:\ \Pr\bigl[\mathcal{A}_{\mathrm{add}}(x,a_1\star x,a_2\star x)=(a_1+a_2)\star x\bigr]\geq1-\mathsf{negl}(\lambda)\Bigr]\geq\frac{\eta(\lambda)}{2}
 \label{eq:add}
\end{align}
for every $\lambda$ satisfying \cref{eq:dh-hyp}, where the inner probability is over the randomness of $\mathcal{A}_{\mathrm{add}}$.
\end{claim}

\begin{proof}
Let $\lambda$ satisfy \cref{eq:dh-hyp}, and write $\eta$ for $\eta(\lambda)$. With probability at least $\eta/2$ over $x\leftarrow \mathbb{S}$, the probability in \cref{eq:dh-hyp} conditioned on $x$ is at least $\eta/2$, since otherwise the probability in \cref{eq:dh-hyp} would be less than $\eta/2+\eta/2$. We fix such an $x$. We also fix $a_1,a_2\in \mathbb{G}$.

$\mathcal{A}_{\mathrm{add}}$ runs the trial of \cref{fig:add} at most $\lceil2\lambda/\eta\rceil$ times. A trial either accepts and outputs a point of $\mathbb{S}$, or rejects. $\mathcal{A}_{\mathrm{add}}$ outputs the output of the first trial that accepts, and it outputs $x$ if no trial accepts.

\begin{figure}[H]
\centering
\fbox{\begin{minipage}{\dimexpr\textwidth-2\fboxsep-2\fboxrule\relax}
Input: $(x,a_1\star x,a_2\star x)$ with $x\in \mathbb{S}$ and $a_1,a_2\in \mathbb{G}$.
\begin{enumerate}
 \item Choose a random set $J\subseteq\{1,\ldots,m\}$ as follows: put $1$ in $J$, and put each $j\in\{2,\ldots,m\}$ in $J$ independently with probability $1/2$.
 \item Sample $h_0,h_1,\ldots,h_m\leftarrow \mathbb{G}$. For each $j\in\{1,\ldots,m\}$, set $K_j\coloneqq h_j\star(a_2\star x)$ if $j\in J$, and $K_j\coloneqq h_j\star x$ if $j\notin J$. Let $K\coloneqq(K_1,\ldots,K_m)$.
 \item Run $\mathcal{B}(x,h_0\star(a_1\star x),K)$ and let $K'=(K'_1,\ldots,K'_m)$ be its output. Reject if $K'\notin \mathbb{S}^m$. For each $j\in\{1,\ldots,m\}$, set $\Delta_j\coloneqq(-h_0-h_j)\star K'_j$.
 \item If $\Delta_j=\Delta_1$ for every $j\in J$ and $\Delta_j=a_1\star x$ for every $j\notin J$, accept and output $\Delta_1$. Otherwise reject.
\end{enumerate}
\end{minipage}}
\caption{One trial of $\mathcal{A}_{\mathrm{add}}$ in \cref{clm:add}.}
\label{fig:add}
\end{figure}

The trial runs $\mathcal{B}(x,(h_0+a_1)\star x,K)$, whose correct answer for the index $j$ is
\begin{align}
 (h_0+a_1)\star K_j=
 \begin{cases}
 (h_0+h_j)\star\bigl((a_1+a_2)\star x\bigr) & \text{if } j\in J,\\
 (h_0+h_j)\star(a_1\star x) & \text{if } j\notin J .
 \end{cases}
 \label{eq:add-correct}
\end{align}
The indices $j\notin J$ are the tests: the trial can compute the correct answers for them, since it is given $a_1\star x$.

We show below that a single trial
\begin{enumerate}
 \item[(i)] accepts and outputs $(a_1+a_2)\star x$ with probability at least $\eta/2$, and
 \item[(ii)] accepts and outputs a point other than $(a_1+a_2)\star x$ with probability at most $2^{1-m}$.
\end{enumerate}
Then $\mathcal{A}_{\mathrm{add}}$ fails to output $(a_1+a_2)\star x$ only in the following two cases.
\begin{itemize}
 \item No trial accepts. By (i), this has probability at most $(1-\eta/2)^{2\lambda/\eta}\leq e^{-\lambda}$.
 \item Some trial accepts and outputs a point other than $(a_1+a_2)\star x$. By (ii) and the union bound over the trials, this has probability at most $\lceil2\lambda/\eta\rceil\cdot2^{1-m}$.
\end{itemize}
The sum of the two bounds is a negligible function of $\lambda$, since $m=32\lambda$ and $\eta$ is an inverse polynomial.

\emph{Proof of (i).} For every $J$, the element $h_0+a_1$ and the points $K_1,\ldots,K_m$ are distributed as $a$ and $K_1,\ldots,K_m$ in \cref{eq:dh-hyp}: $h_0+a_1$ is uniform over $\mathbb{G}$ because $h_0$ is, and by \cref{lem:os} the points $K_1,\ldots,K_m$ are uniform over $\mathbb{G}\star x$ and independent of each other and of $h_0$. Hence, by the choice of $x$, we have $K'_j=(h_0+a_1)\star K_j$ for every $j$ with probability at least $\eta/2$. In this case, by \cref{eq:add-correct}, $\Delta_j=(-h_0-h_j)\star K'_j$ is $(a_1+a_2)\star x$ for every $j\in J$ and $a_1\star x$ for every $j\notin J$. Hence the trial accepts and outputs $\Delta_1=(a_1+a_2)\star x$.

\emph{Proof of (ii).} Suppose that the trial accepts and $\Delta_1\neq(a_1+a_2)\star x$. Note that $K'_j=(h_0+h_j)\star\Delta_j$ for every $j$. For every $j\in J$, we have $\Delta_j=\Delta_1\neq(a_1+a_2)\star x$, and hence $K'_j\neq(h_0+h_j)\star\bigl((a_1+a_2)\star x\bigr)=(h_0+a_1)\star K_j$ by \cref{eq:add-correct}. For every $j\notin J$, we have $\Delta_j=a_1\star x$, and hence $K'_j=(h_0+h_j)\star(a_1\star x)=(h_0+a_1)\star K_j$ by \cref{eq:add-correct}. Therefore
\begin{align}
 J=\{j:K'_j\neq(h_0+a_1)\star K_j\} .
 \label{eq:add-J}
\end{align}
Hence it suffices to show that \cref{eq:add-J} holds with probability at most $2^{1-m}$. This follows from the following two facts.
\begin{itemize}
 \item The set on the right-hand side of \cref{eq:add-J} is independent of $J$ as a random variable. Indeed, for every $j$, the point $K_j$ is $h_j\star(a_2\star x)$ or $h_j\star x$ for a uniform $h_j$, and hence it is uniform over $\mathbb{G}\star x$ in both cases by \cref{lem:os}. Therefore the distribution of $(h_0,K)$ is the same for every $J$, i.e., $(h_0,K)$ is independent of $J$. The set is determined by $h_0$, $K$, and $K'$, and $\mathcal{B}$ computes $K'$ from $(x,(h_0+a_1)\star x,K)$ without using $J$.
 \item The set $J$ is equal to each fixed set with probability at most $2^{-(m-1)}=2^{1-m}$, since each $j\in\{2,\ldots,m\}$ is in $J$ independently with probability $1/2$.\qedhere
\end{itemize}
\end{proof}

\paragraph{Step 2: from adding to inverting.}
For $x\in \mathbb{S}$, let $\mathcal{O}_x$ be the unitary that maps $|a_1\star x,a_2\star x,t\rangle$ to $|a_1\star x,a_2\star x,t\oplus((a_1+a_2)\star x)\rangle$ for all $a_1,a_2\in \mathbb{G}$ and all strings $t$ of the same length as the encoding of a point in $\mathbb{S}$, and that acts as the identity if the first two registers do not hold a pair of points of $\mathbb{G}\star x$. It is well defined, since $(a_1+a_2)\star x=a_1\star(a_2\star x)=a_2\star(a_1\star x)$ depends on $a_1$ and $a_2$ only through $a_1\star x$ and $a_2\star x$.

\begin{lemma}[\cite{EPRINT:GPSV18}]\label{lem:gpsv}
There is a QPT algorithm $\mathcal{A}_{\mathrm{GPSV}}$ with oracle access to $\mathcal{O}_x$ that satisfies
\begin{align}
 \Pr\left[a'\in \mathbb{G}\ \land\ a'\star x=y\ \middle|\ a'\leftarrow\mathcal{A}_{\mathrm{GPSV}}^{\mathcal{O}_x}(x,y,g_1,\ldots,g_d)\right]\geq1-\mathsf{negl}(\lambda)
 \label{eq:gpsv}
\end{align}
for every $x\in \mathbb{S}$, every $y\in \mathbb{G}\star x$, and every $g_1,\ldots,g_d\in \mathbb{G}$ that generate $\mathbb{G}$.
\end{lemma}

\begin{proof}[Proof of \cref{lem:inv}]
On input $(x,y)$, $\mathcal{A}$ samples $g_1,\ldots,g_d\leftarrow \mathbb{G}$, runs $\mathcal{A}_{\mathrm{GPSV}}(x,y,g_1,\ldots,g_d)$ of \cref{lem:gpsv}, and outputs its output. Here, each call to $\mathcal{O}_x$ is replaced by the following circuit.
\begin{enumerate}
 \item Copy the first two input registers into fresh registers by CNOT gates. Run $\mathcal{A}_{\mathrm{add}}$ of \cref{clm:add} on $x$ and these copies, where its coins are prepared in superposition and every measurement is replaced by CNOT gates onto fresh qubits.
 \item XOR the output of $\mathcal{A}_{\mathrm{add}}$ into the third input register.
 \item Undo step 1.
\end{enumerate}
Each call uses fresh work registers, and each run of $\mathcal{B}$ uses a fresh copy of its advice. Polynomially many copies of a purification of this advice suffice for $\mathcal{A}$.

Fix $\lambda$ satisfying \cref{eq:dh-hyp} and $x$ satisfying the event in \cref{eq:add}. We show that, for every $y\in \mathbb{G}\star x$, the output $a'$ of $\mathcal{A}(x,y)$ satisfies $a'\in\mathbb{G}$ and $a'\star x=y$ except with negligible probability. Since the event in \cref{eq:add} occurs with probability at least $\eta(\lambda)/2$ over $x\leftarrow \mathbb{S}$, this proves \cref{eq:inv}.

\emph{With the oracle $\mathcal{O}_x$.} By~\cite{KitSheVya02}, $d$ uniformly random elements of a finite abelian group $\mathbb{G}$ generate $\mathbb{G}$ except with probability at most $|\mathbb{G}|/2^d\leq2^{-4\lambda}$, since $|\mathbb{G}|\leq2^\ell$ and $d=\ell+4\lambda$. If $g_1,\ldots,g_d$ generate $\mathbb{G}$, then $\mathcal{A}_{\mathrm{GPSV}}^{\mathcal{O}_x}(x,y,g_1,\ldots,g_d)$ outputs such an $a'$ except with negligible probability by \cref{eq:gpsv}.

\emph{With the circuit.} The algorithm $\mathcal{A}_{\mathrm{GPSV}}$ queries $\mathcal{O}_x$ only on pairs of points of $\mathbb{G}\star x$~\cite{EPRINT:GPSV18}. On such inputs, $\mathcal{A}_{\mathrm{add}}$ errs with negligible probability. Hence, as in~\cite{BBBV97}, replacing a call to $\mathcal{O}_x$ by the circuit changes the state of the algorithm only by a negligible amount in norm, and so does replacing all the polynomially many calls. Therefore $\mathcal{A}(x,y)$ also outputs such an $a'$ except with negligible probability.
\end{proof}

\begin{proof}[Proof of \cref{thm:csg}]
The CSG of \cref{fig:csg} has four messages, and its correctness is shown in \cref{sec:csg-protocol}. For search security, suppose that a malicious QPT receiver $\mathcal{R}^*$ outputs $(\sigma_0,\sigma_1)$ with non-negligible probability $\varepsilon$. Then $\varepsilon\geq\kappa$ for an inverse polynomial $\kappa=\kappa(\lambda)$ and infinitely many $\lambda$. For these $\lambda$, the algorithm $\mathcal{B}$ of \cref{lem:batch} satisfies \cref{eq:dh-hyp} with $\eta\coloneqq\kappa^3/2$, since $(\kappa-2^{-2\lambda})^3\geq\eta$ for all sufficiently large $\lambda$. By \cref{lem:inv}, there is a QPT algorithm that inverts the action with probability at least $\eta/2-\mathsf{negl}(\lambda)$ for infinitely many $\lambda$, contradicting \cref{def:ow}.
\end{proof}

%% file: fig_osp_reduction.tex
\begin{tikzpicture}[
  >={Stealth[length=2.2mm]},
  font=\small,
  lane/.style={draw=none, font=\normalsize\bfseries, align=center},
  box/.style={draw, rounded corners=2pt, fill=gray!8, align=center, inner sep=4pt},
  msg/.style={->, thick},
  lbl/.style={fill=white, inner sep=1.5pt, align=center},
  life/.style={dashed, gray!70, thin}
]
  \coordinate (C) at (0,0);
  \coordinate (R) at (5.6,0);
  \coordinate (S) at (11.2,0);

  \node[lane, box, fill=blue!8, text width=3.8cm]  (hC) at (C)
    {CSG sender $\mathcal{S}$\\[-1pt]\footnotesize\mdseries(honest)};
  \node[lane, box, fill=red!8, text width=4.2cm]   (hR) at (R)
    {$\mathcal{R}_{\mathrm{csg}}$\\[-1pt]\footnotesize\mdseries(malicious receiver against the CSG)};
  \node[lane, box, fill=green!10, text width=4.2cm] (hS) at (S)
    {$\mathcal{R}_{\mathrm{osp}}$\\[-1pt]\footnotesize\mdseries(malicious receiver\\against weak OSP)};

  \coordinate (y1) at ($(hC.south)+(0,-0.95)$);
  \draw[<->, thick] (C |- y1) -- node[lbl, above] {messages of the CSG} (R |- y1);
  \draw[<->, thick] (R |- y1) -- node[lbl, above] {forwarded unchanged} (S |- y1);
  \node[box, text width=3.6cm, anchor=north] (c1) at ($(C |- y1)+(0,-0.35)$)
    {Outputs $(\sigma_0,\sigma_1,\theta)$};
  \node[box, text width=3.6cm, anchor=north] (s1) at ($(S |- y1)+(0,-0.35)$)
    {State after the CSG:\\ $|\xi\rangle$};

  \node[box, text width=6.4cm, anchor=north] (r1) at ($(R |- c1.south)+(0,-0.5)$)
    {Samples $c\leftarrow\{0,1\}$, runs the\\ Goldreich--Levin algorithm,\\ and obtains $\widehat{\sigma}$};

  \coordinate (y5) at ($(r1.south)+(0,-0.7)$);
  \draw[msg] (R |- y5) -- node[lbl, above] {$\widehat{\sigma}$} (C |- y5);
  \node[box, text width=3.6cm, anchor=north] (c2) at ($(C |- y5)+(0,-0.3)$)
    {$\mathcal{R}_{\mathrm{csg}}$ wins iff the output\\ equals $(\sigma_0,\sigma_1)$};

  \begin{scope}[on background layer]
    \foreach \h in {hC,hR,hS} {
      \draw[life] (\h.south) -- (\h.south |- c2.south);
    }
  \end{scope}
\end{tikzpicture}